\documentclass[  reprint,  amsmath,amssymb,  aps, pra]{revtex4-2}
\usepackage{graphicx}%
\usepackage{dcolumn}%
\usepackage{bm}%
\usepackage[utf8]{inputenc}
\usepackage[T1]{fontenc}
\usepackage{physics}
\usepackage{amsmath}
\usepackage{xcolor}
\usepackage{etoolbox}

\usepackage{placeins}

\usepackage[most]{tcolorbox}
\usepackage{tikz}
\usepackage{relsize}
\usepackage[normalem]{ulem}
\AtBeginDocument{%
  \setlength{\parindent}{0pt}%
  \setlength{\parskip}{0pt}%
}

\usepackage{amsfonts}
\usepackage{xurl}
\usepackage[colorlinks=true,linkcolor=black,citecolor=black,urlcolor=blue]{hyperref}
\hypersetup{
  pdftitle={Competing Chirality and Alignment Generate Active Turbulence},
  pdfauthor={Divya Kushwaha, Biswajit Maji, Rahul Pandit, Shradha Mishra}
}

\makeatletter
\newskip\arxiv@bodyparskip
\newif\ifarxiv@headingparskip
\newcommand*\arxiv@restorebodyparskip{%
  \ifarxiv@headingparskip
    \parskip=\arxiv@bodyparskip
    \arxiv@headingparskipfalse
  \fi
}
\AtBeginDocument{%
  \patchcmd{\section}
    {0.8cm \@plus1ex \@minus .2ex}{8pt \@plus2pt \@minus1pt}
    {}{\PackageWarning{arxiv}{Section spacing patch failed}}%
  \patchcmd{\section}{0.5cm}{3pt}
    {}{\PackageWarning{arxiv}{Section spacing patch failed}}%
  \patchcmd{\subsection}
    {.8cm \@plus1ex \@minus .2ex}{6pt \@plus2pt \@minus1pt}
    {}{\PackageWarning{arxiv}{Subsection spacing patch failed}}%
  \patchcmd{\subsection}{.5cm}{2pt}
    {}{\PackageWarning{arxiv}{Subsection spacing patch failed}}%
  \patchcmd{\subsubsection}
    {.8cm \@plus1ex \@minus .2ex}{6pt \@plus2pt \@minus1pt}
    {}{\PackageWarning{arxiv}{Subsubsection spacing patch failed}}%
  \patchcmd{\subsubsection}{.5cm}{2pt}
    {}{\PackageWarning{arxiv}{Subsubsection spacing patch failed}}%
  \patchcmd{\@sect@ltx}{\begingroup}
    {\begingroup\setlength{\parskip}{0pt}}
    {}{\PackageWarning{arxiv}{Numbered heading paragraph patch failed}}%
  \patchcmd{\@ssect@ltx}{\begingroup}
    {\begingroup\setlength{\parskip}{0pt}}
    {}{\PackageWarning{arxiv}{Unnumbered heading paragraph patch failed}}%
  \apptocmd{\@afterheading}{%
    \ifarxiv@headingparskip\else
      \arxiv@bodyparskip=\parskip
    \fi
    \arxiv@headingparskiptrue
    \parskip=0pt
    \everypar\expandafter{\the\everypar\arxiv@restorebodyparskip}%
  }{}{\PackageWarning{arxiv}{Heading paragraph spacing patch failed}}%
}
\patchcmd{\@email}
  {\href{mailto:#2}{#2}}
  {{\hypersetup{urlcolor=black}\href{mailto:#2}{#2}}}
  {}{\PackageWarning{arxiv}{Email colour patch failed}}
\let\arxiv@originalabstractproduce\frontmatter@abstract@produce
\renewcommand{\frontmatter@abstract@produce}{%
  \begingroup
  \let\preprintsty@sw\@secondoftwo
  \arxiv@originalabstractproduce
  \endgroup
}
\makeatother

\begin{document}

\title{Competing Chirality and Alignment Generate Active Turbulence}

\author{Divya Kushwaha\textsuperscript{1}}
\email{divyakushwaha.rs.phy22@itbhu.ac.in}

\author{Biswajit Maji\textsuperscript{2}}
\email{biswajitmaji@iisc.ac.in}

\author{Rahul Pandit\textsuperscript{2}}
\email{rahul@iisc.ac.in}
\author{Shradha Mishra\textsuperscript{1}}
\email{smishra.phy@itbhu.ac.in}

\affiliation{
\textsuperscript{1} Department of Physics, Indian Institute of Technology Varanasi \\
\textsuperscript{2}Centre for Condensed Matter Theory, Department of Physics, Indian Institute of Science
}

\begin{abstract}
Active turbulence describes chaotic, multiscale flows generated by self-driven constituents despite negligible inertia. Its known realizations typically rely on hydrodynamic interactions, active stresses, or momentum-conserving fluids. Whether comparable turbulent dynamics can emerge in active matter, where momentum is dissipated to a substrate, remains unclear. We show that a binary mixture of oppositely rotating polar active particles provides a minimal model that displays a route to active turbulence without solvent-mediated momentum transport. The competition between polar alignment and intrinsic chirality produces a hierarchy of collective processes: coherent flocking generates density inhomogeneities, dynamic segregation creates interfaces between oppositely rotating populations, and interfacial shear nucleates vortices that continually interact and reorganize into a multiscale turbulent state. Distinct dynamical regimes ranging from coherent flocking through strong and weak turbulence to a weakly segregated homogeneous state arise from the competition between self-propulsion and chirality. Despite its persistent multiscale vortical motion, the turbulent state occurs at low Reynolds numbers, demonstrating a route to turbulence that is fundamentally different from inertial or hydrodynamic instabilities. Our results establish that chiral-active mixtures provide a simple setting in which polar order, density transport, and intrinsic rotation combine to generate active turbulence through dynamically evolving structures.
\end{abstract}

\maketitle
\thispagestyle{plain}
\clearpage
\raggedbottom
\setlength{\parskip}{0.75\baselineskip}

\section{Introduction}
\label{sec:Intro}
Turbulence in active fluids~\cite{marchetti2013hydrodynamics,bratanov2015new,bechinger2016active,thampi2016activeA,alert2022active,mukherjee2023intermittency,kiran2023irreversibility,pandit2025particles,jain2025instabilities,kiran2025onset} continues to gain prominence with every passing year. In such far-from-equilibrium active turbulence, self-driven constituents generate chaotic vortical flows despite negligible fluid inertia~\cite{wensink2012meso,dunkel2013fluid,sanchez2012spontaneous}. Furthermore, active turbulence is sustained by continuous energy injection at microscopic or mesoscopic scales, unlike conventional inertial fluid turbulence~\cite{kolmogorov1941dissipation,frisch1995turbulence,biferale2005anisotropy,boffetta2012two,pandit2017overview}. Examples include turbulence-like flows that have been observed in dense bacterial and algal suspensions~\cite{wensink2012meso,dunkel2013fluid,baruah2026first}, microtubule-motor active nematics~\cite{sanchez2012spontaneous,thampi2016active}, motile cell layers~\cite{alert2022active}, and assemblies of active rotors~\cite{kokot2017active,maji2025emergent}.\\
However, the mechanisms underlying vortex dynamics depend on the system we consider: swimmer suspensions are often coupled through fluid-mediated hydrodynamic interactions~\cite{wensink2012meso,dunkel2013fluid,marchetti2013hydrodynamics}; active nematics are driven by active stresses and defect dynamics~\cite{alert2020universal,alert2022active}; and rotor suspensions generate flows through particle-induced rotation and hydrodynamic coupling~\cite{kokot2017active,maji2025emergent}.
Can multiscale turbulent dynamics arise when momentum is continuously dissipated to a substrate and collective behavior is governed by the competing roles of self-propulsion, alignment, density fluctuations, and intrinsic rotation? We begin by positing that chiral active matter provides a natural setting in which we can address this important question; then we show, for the first time, that it is indeed possible to uncover active turbulence here.\\
To set the stage for our investigations, we recall that flagellated bacteria provide a biological realization of chiral active matter: \textit{Escherichia coli (E. coli)} exhibit curved and circular swimming near solid boundaries by virtue of the chirality of their rotating flagellar bundles and their hydrodynamic interactions with surfaces~\cite{lauga2006swimming,grober2026hydrodynamic}. This microscopic chirality can propagate to the collective scale, with \textit{E. coli} suspensions generating persistent torques and chiral assembly of passive objects~\cite{grober2023unconventional}. Similar chiral propulsion occurs in spermatozoa, whose asymmetric flagellar beating produces helical and twisted-ribbon trajectories~\cite{su2013sperm}. In addition, hydrodynamic interactions between chiral microswimmers can synchronize their rotational motion, including in racemic mixtures of oppositely handed swimmers~\cite{samatas2023hydrodynamic}. By contrast, coordinated flagellar activity in multicellular swimmers, such as \textit{Volvox}, produces collective propulsion and hydrodynamic interactions~\cite{drescher2009dancing}. \textcolor{black}{In another flagellated alga, \textit{Chlamydomonas reinhardtii}, clockwise-spinning cells form clusters that orbit counterclockwise~\cite{eisenmann2026chirality}}. These observations suggest that intrinsic chirality, polar activity, and interactions between chiral populations can generate rich collective dynamics and organized nonequilibrium states.\\
However, it is still not clear, how intrinsic rotation reorganizes collective dynamics when it competes directly with local polar alignment remains unclear? Binary mixtures of oppositely rotating active particles provide a minimal setting in which persistent self-propulsion, polar alignment, and opposite intrinsic rotations can coexist, generating competing length and time scales; this has no equilibrium analogue~\cite{kushwaha2025flocking,benisty2015antibiotic,liebchen2017collective,levis2019simultaneous,huang2024collective}. Such mixtures have been shown to exhibit flocking, species segregation, chiral sorting, and rotating clusters~\cite{toner1995long,vicsek1995novel,kushwaha2025flocking,liebchen2017collective,mijalkov2013sorting,maitra2019spontaneous}. If the chirality is weak, polar alignment can promote extended coherent motion; in contrast, rapid rotation disrupts orientational order before large-scale structures develop. The intermediate regime, where alignment and rotation compete, provides a natural setting in which we can ask whether multiscale vortical dynamics can emerge without relying on solvent-mediated momentum transport or prescribed active stresses.

\begin{figure*}[!hbtp]
\centering
\includegraphics[width=\linewidth,height=0.55\textheight,keepaspectratio]{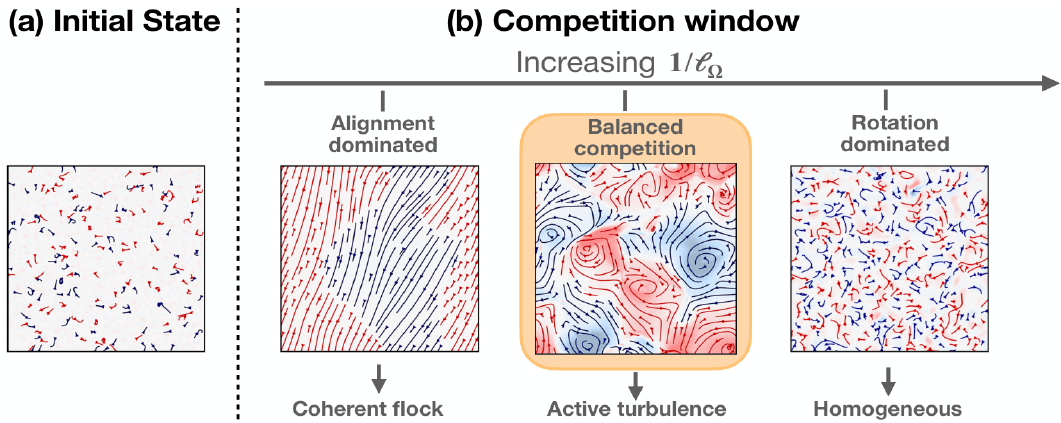}
\caption{\textbf{Alignment--chirality competition and the emergence of active turbulence} Background colour shows the density-difference field $\Delta\rho=\rho_+-\rho_-$; red and blue denote regions enriched in the $+$ (anticlockwise) and $-$ (clockwise) species, respectively, and white denotes a locally well-mixed region. Curves are streamlines of the two polar fields plotted separately, in red for $\bm{U}_+$ and in dark blue for $\bm{U}_-$, with arrowheads giving the local direction of $\bm{U}$. \textbf{(a)}: Initial state: a homogeneous mixture with small-amplitude random fluctuations and no macroscopic polar order, giving a fine-grained density contrast and short, disordered streamlines of both species. \textbf{(b)}: Collective states within the competition window, ordered by the inverse chiral turning length $1/\ell_\Omega=|\Omega|/v_0$, which increases from left to right. For small $1/\ell_\Omega$ (alignment-dominated regime) each species forms long, smooth, nearly parallel streamlines, with very weak density segregation; for intermediate values of $1/\ell_\Omega$ (balanced-competition regime), these domains break into an interface-rich pattern threaded by closed, multiscale streamlines; if $1/\ell_\Omega$ is large (rotation-dominated regime), the streamlines are short and fragmented, and red and blue curves interpenetrate rather than occupying separate domains. Also, the color contrast of red and blue regions decreases, and the system approaches the homogeneous state.}
\label{fig1}
\end{figure*}
To explore crossovers from weak to strong chirality and the competition between alignment and chirality, we develop a minimal continuum model for chiral polar mixtures in Section~\ref{subsec:minmodel}. We then combine theoretical analysis and extensive direct numerical simulations (DNSs) of this model (Section on Model and Methods) to demonstrate that our model for chiral active mixtures displays intriguing nonequilibrium statistically steady states [Section~\ref{subsec:NESS}]. In particular, we uncover a turbulent state at \textit{low Reynolds numbers} \cite{pandit2026low} %
in our substrate-damped binary chiral mixture. When polar alignment competes with chiral reorientation, coherent flocking generates density inhomogeneities and dynamic segregation; evolving interfaces give rise to multiscale vortical flows. By tuning the chiral rotation rate, we discover a sequence of dynamical regimes spanning coherent flocking, strong and weak turbulence, and a weakly segregated homogeneous state, accompanied by a change in kinetic-energy transfer from predominantly forward cascade to an inverse cascade across wavenumber scales [Sections~\ref{subsec:dyn} and \ref{subsec:Ek}]. We also show how to characterize the intermittency in the turbulent states [Section~\ref{subsec:sfun}]. Our results establish a route to active turbulence based on the interplay of polar order, density transport, and dynamically generated interfaces, without solvent-mediated momentum transport or prescribed active-nematic stresses.

\subsection{Minimal continuum theory of chiral polar mixtures}
\label{subsec:minmodel}
We consider a two-dimensional continuum description of a binary active mixture with two local polar fields that rotate with equal magnitude and opposite handedness. Coupling to a substrate continuously dissipates momentum, which is not a conserved hydrodynamic variable. The substrate defines a preferred rest frame; consequently, this system does not have Galilean invariance. The model combines density conservation, polar alignment, active transport, chiral reorientation, and local coupling between the two components. It contains no ambient-fluid velocity field, momentum-conserving hydrodynamic transport, long-range fluid-mediated interactions, or prescribed active-nematic stress.\\
The coarse-grained fields are the number densities $\rho_{\pm}({\bf r}, t)$ and the orientation fields ${\bm U}_{\pm}({\bf r}, t)$ of the clockwise and anticlockwise directions, respectively. The density of each component evolves according to
\begin{eqnarray}
\partial_t \rho_\pm
&=&-\nabla\cdot\left[v_0 \left(\bm{U}_\pm \rho_\pm\right)-\mu_1 \nabla \rho_\pm\right]\,
\label{eq:density}
\end{eqnarray}
where $v_0$ is the self-propulsion speed and $\mu_1$ is the density diffusivity. On the right-hand side (RHS) of Eq.~\eqref{eq:density} the first term represents the active density transport by the local polar motion, whereas the second term relaxes density gradients. The polar velocity field obeys
\begin{eqnarray}
\partial_t \bm{U}_\pm + \lambda_1 (\bm{U}_\pm\cdot\nabla)\bm{U}_\pm &=&\alpha_0(\rho)\,\bm{U}_\pm -\alpha_2 |\bm{U}_+ + \bm{U}_-|^2 \bm{U}_\pm\nonumber\\
&-& v_0 \nabla P_\pm  + \lambda_2 \bm{U}_\pm (\nabla\cdot \bm{U}_\pm)\nonumber\\ & +& \lambda_3 \nabla |\bm{U}_\pm|^2
+ \Omega_\pm \,\hat{\bm{z}}\times \bm{U}_\pm \nonumber\\
&+& \mu_2 \rho_\pm \bm{U}_\mp
+ \nu \nabla^2 \bm{U}_\pm\,;
\label{eqn:velocity}
\end{eqnarray}
 $(P_\pm =\rho_\pm)$ is the pressure due to the density of particles.
The density-dependent coefficient
\begin{equation}
\alpha_0(\rho)
=\frac{1}{\tau}\left(\frac{\rho}{\rho_c}-1\right)\,,
\label{eq:alpha}
\end{equation}
where \(\rho=\rho_++\rho_-\),
\begin{figure*}[!hbtp]
\centering
\includegraphics[width=\linewidth,height=0.77\textheight,keepaspectratio]{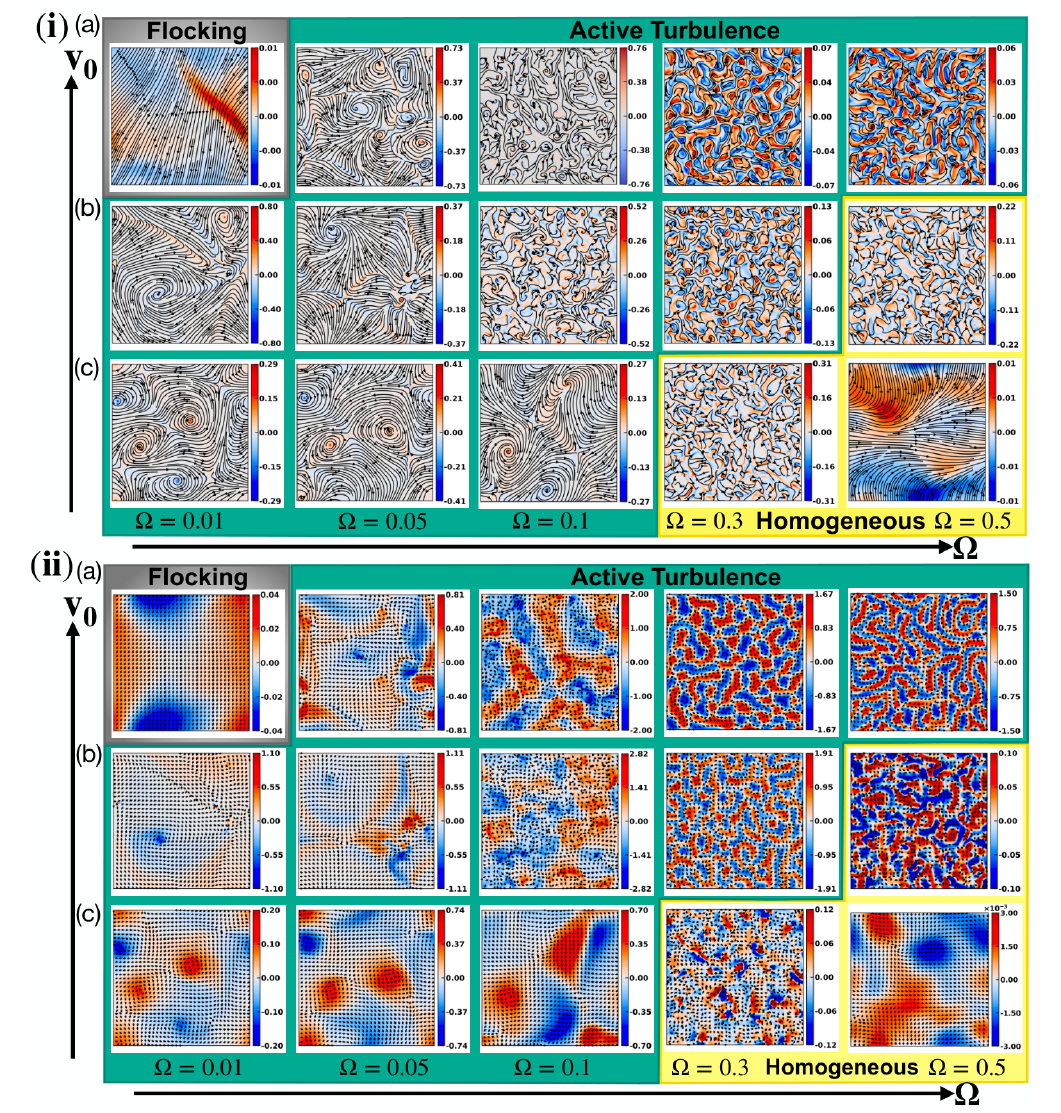}
\caption{\textbf{Nonequilibrium statistically steady states (NESSs) of a chiral active mixture.} Snapshots for different NESSs  in the $\Omega$-$v_0$ plane; here,  $\Omega$ is the intrinsic-rotation frequency and $v_0$ is the self-propulsion speed. The background colours of each box identify the three primary NESSs: flocking (gray), active turbulence (green), and the homogeneous state (yellow). \textbf{(i)}: Representative steady-state snapshots of the  vorticity fields, $\omega=\left[\nabla\times(\bm{U}_++\bm{U}_-)\right]_z$ overlaid with orientation streamlines (black curves). Red and blue denote positive and negative vorticity, corresponding to anticlockwise and clockwise local rotation, respectively, thereby visualizing the spatial organization of vortical motion. \textbf{(ii)}: Corresponding density-difference field, $\Delta\rho=\rho_+-\rho_-$, visualizing the degree and morphology of dynamic species segregation. Red and blue denote regions enriched in the $+$ and $-$ chiral species, corresponding to anticlockwise and clockwise local rotation, respectively. \textbf{a}-\textbf{c}: Rows for $v_0=1.0$, $v_0=0.5$, and $v_0=0.1$, respectively. Within each row, $\Omega$ increases from left to right as indicated. The balanced competition between alignment and chirality produces dynamically segregated domains and intense, multiscale vorticity in the active-turbulence regime. As $\Omega$ increases, both the segregation contrast and the vorticity magnitude are suppressed; this is consistent with the crossover towards the homogeneous state.}
\label{fig2}
\end{figure*}
governs the local tendency towards polar order. Here, $\rho_c$ is the critical density for polar ordering, and $\tau$ is the corresponding relaxation timescale. The linear ordering term $\alpha_0(\rho)\bm{U}_\pm$ damps the polar fields when $\rho<\rho_c$,  for which $\alpha_0<0$, and amplifies them when $\rho>\rho_c$, for which $\alpha_0>0$. The nonlinear saturation term $-\alpha_2|\bm{U}_++\bm{U}_-|^2\bm{U}_\pm$, where $\alpha_2>0$, limits the growth of the combined polar field and stabilizes a finite-amplitude flocking state.\\
The nonlinear advection and compressibility terms with coefficients $\lambda_1$, $\lambda_2$, and $\lambda_3$, respectively, in Eqs.~\eqref{eqn:velocity} govern the transport and deformation of the polar fields. Because momentum is continuously dissipated to the substrate, these coefficients are independent phenomenological parameters; in particular, %
$\lambda_1$ is not constrained by Galilean invariance. Together with the pressure-type density-gradient term $-v_0\nabla P_\pm$, these nonlinear contributions couple density variations to collective motion, allowing locally ordered regions to advect, compress, and reshape the surrounding density field. The diffusive contribution $\nu\nabla^2\bm{U}_\pm$ regularizes sharp velocity gradients at small length scales.\\
Intrinsic rotation enters through the term $(\Omega_\pm\hat{\mathbf z}\times\bm{U}_\pm)$, which continuously turns the local polar fields in opposite directions for the two species. This reorientation competes with alignment-induced persistence and limits the lifetime of coherently moving flocks. \textcolor{black}{The $\Omega = |\Omega_{\pm}|$ sets the strength of rotation, defined as chirality of the particles. } The interspecies coupling $(\mu_2\rho_\pm\bm{U}_\mp)$ makes the polar motion of each population responsive to the local density and the motion of the other population. In combination with opposite rotations, this coupling frustrates the formation of a spatially uniform polar state and promotes dynamic segregation into regions with distinct collective velocities. The velocity mismatch across the resulting interfaces generates strong shear and can, in turn, seed localized vortical structures.\\
We non-dimensionalize times by the polar-order relaxation time $\tau$ and length by $\ell_0=\sqrt{\nu\tau}$, the distance over which the polar field diffuses during one relaxation time. Unless otherwise stated, the two components have equal mean densities, $(\langle\rho_+\rangle=\langle\rho_-\rangle=3 \rho_c /4)$, so that in the mean-field limit $\alpha_0(\rho) > 0$.
The  self-propulsion speed $v_0$ and the magnitude of the  rotation frequency $\Omega$ are the principal control parameters. Their ratio defines the chiral turning length, $\ell_\Omega=v_0/|\Omega|$, which measures the distance associated with active transport during the chiral reorientation time $1/|\Omega|$. All other parameters are held fixed; we provide their values in the Section on Model and Methods, along with details of the numerical methods, boundary conditions, and parameter-sensitivity tests.
\begin{figure*}[!hbtp]
\centering
\includegraphics[width=\linewidth,height=0.55\textheight,keepaspectratio]{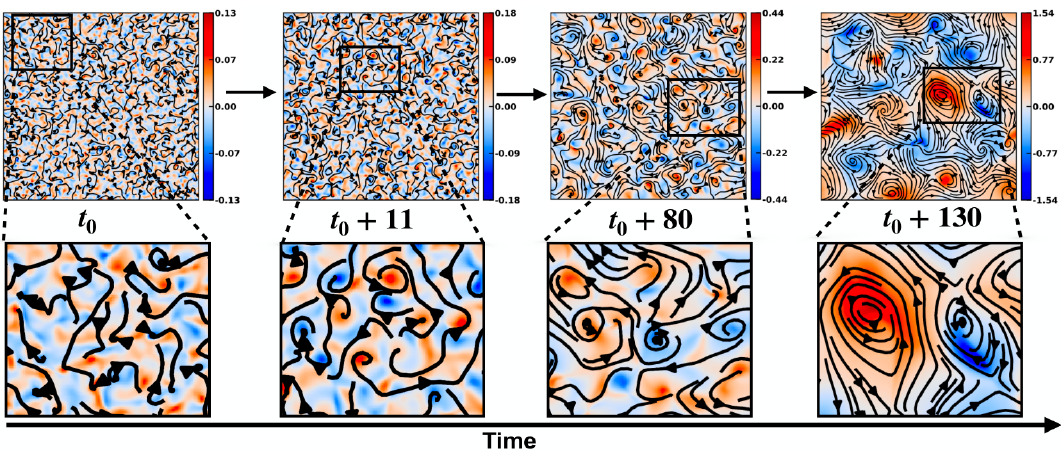}
\caption{\textbf{Emergence of active turbulence through dynamic segregation and vortex formation.} Time evolution of the orientation streamlines (black curves with arrows) overlaid on the local density-difference field, $\Delta\rho = \rho_+ - \rho_-$ (color map: red for $\Delta\rho > 0$, blue for $\Delta\rho < 0$). From left to right, the snapshots illustrate the successive stages of vortex formation. At early times ($t_0$), macroscopic polar flocks advect particles, creating elongated, phase-segregated domains. As the intrinsic chirality continuously rotates the propulsion directions, alignment becomes frustrated at the interfaces between these oppositely rotating domains, generating large velocity gradients and intense interfacial shear ($t_0 + 11$). This interfacial shear forces the streamlines to bend around local density heterogeneities, nucleating small, localized vortical structures ($t_0 + 80$). Through continuous injection of energy, these small vortices merge and organize into a mature, macroscopic coherent vortex at later times ($t_0 + 130$). The enlarged lower panels detail the local streamline rearrangements driving the transition from interfacial shear to a macroscopic vortex.}
\label{fig3}
\end{figure*}

\subsection{Nonequilibrium statistically steady states}
\label{subsec:NESS}
We first examine how the competition between self-propulsion and chiral reorientation selects the nonequilibrium statistically steady state (NESS) of our chiral active mixture. Representative density-difference and streamline configurations for the limiting cases are shown in Figure~\ref{fig1}. The system is initialized as a spatially homogeneous mixture of the two components with no macroscopic polar order (Figure~\ref{fig1}a). The inverse chiral turning length $1/\ell_{\Omega}$ then selects the collective state (Figure~\ref{fig1}b). At small $1/\ell_{\Omega}$, alignment-induced persistence produces a coherent polar flock, whereas at large $1/\ell_{\Omega}$, rapid reorientation prevents persistent collective motion and yields a nearly homogeneous state. Active turbulence emerges in the intervening competition window, where the two species segregate into domains whose interfaces continually nucleate and reorganize vortices.\\
\begin{figure*}[!hbtp]
\centering
\includegraphics[width=\linewidth,height=0.55\textheight,keepaspectratio]{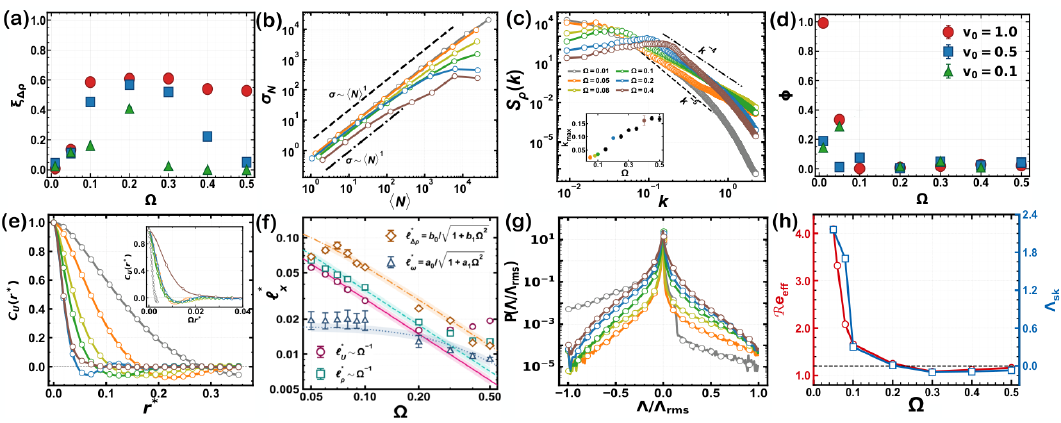}
\caption{\textbf{Segregation, collective order and multiscale flow signatures across chirality.} Results are shown as a function of the intrinsic rotation frequency $\Omega$ at fixed self-propulsion speed $v_0=1.0$, unless stated otherwise. \textbf{(a)} Global density-difference order parameter, $\zeta_{\Delta\rho}$, for $v_0=1.0$, $0.5$ and $0.1$. Its non-monotonic variation identifies maximal dynamic species segregation at intermediate chirality; the dotted line, $\zeta_{\Delta\rho}\simeq0.1$, marks the crossover towards the homogeneous state at large $\Omega$. \textbf{(b)} Standard deviation of the subcell particle number per species, $\sigma_N$, versus its mean value, $\langle N\rangle$, on logarithmic axes for different $\Omega$. The dashed reference line indicates giant-number-fluctuation scaling, $\sigma_N\sim\langle N\rangle$; increasing chirality restricts this enhanced scaling to smaller subcells. \textbf{(c)} Averaged static structure factor of the density field, $S_{\rho}(k)$, versus wavenumber $k$. The redistribution of spectral weight towards larger wavenumbers with increasing $\Omega$ indicates fragmentation of extended density domains; dashed lines show fitted spectral slopes. Inset, peak wavenumber $k^{\max}$ of $S_\rho(k)$ versus the $\Omega$. \textbf{(d)} Steady-state global polar order parameter average over species, $\langle\Phi\rangle_t$, versus $\Omega$ for different $v_0$, showing the suppression of macroscopic flocking by chirality. \textbf{(e)} Equal-time velocity correlation function averge over species, $C_{U}(r^*)$, versus normalized separation $r^*=r/L$. The more rapid decay at larger $\Omega$ demonstrates the reduction of the spatial extent of coherent motion; inset, correlations plotted against scaled separation. \textbf{(f)} Characteristic spectral length scales of the velocity, density, density-difference and vorticity fields versus $\Omega$ on logarithmic axes. Guide lines indicate $\ell_{U}^*$, $\ell_{\rho}^* \sim \Omega^{-1}$ and $\ell_{\Delta\rho}^* \sim b_0/ \sqrt{1+b_1\Omega^2}$, whereas $\ell_{\omega}^*\sim a_0/ \sqrt{1+a_1\Omega^2}$ Eq.~\eqref{eq:lc} in the Supplementary Information. \textbf{(g)} Probability distributions of the normalized Okubo-Weiss parameter, $P(\Lambda/\Lambda_{\rm rms})$, for different $\Omega$, showing the chirality-dependent evolution of rotation- and strain-dominated flow regions. \textbf{(h)} Effective Reynolds number, $\mathcal{R}e_{\rm eff}$ (red, left axis), and Okubo-Weiss skewness, $\Lambda_{\rm sk}$ (blue, right axis), versus $\Omega$. Chirality reduces large-scale advective transport and flow asymmetry, while $\mathcal{R}e_{\rm eff}$ remains of order unity.}
\label{fig4}
\end{figure*}
Figure~\ref{fig2} presents the nonequilibrium statistically stationary states of our model in the $(v_0,\Omega)$ parameter space via pseudocolor plots of the vorticity field, $\omega=\left[\nabla\times(\bm{U}_++\bm{U}_-)\right]_z$, overlaid with local-orientation streamlines in panel \textbf{(i)}, and corresponding pseudocolor plots of the density-difference field, $\Delta\rho=\rho_+-\rho_-$, overlaid with the orientation field (black arrows), in panel \textbf{(ii)}. The gray, green, and yellow backgrounds identify flocking, active turbulent, and homogeneous regimes, respectively. If the chirality is weak, then the plots of $\Delta\rho$ show large-scale structures associated with extended coherent motion and weak rotational flow. In contrast, strong chirality suppresses these structures, resulting in weak density contrast and vorticity. Active turbulent flows emerge at intermediate chirality (green-shaded region in Figure~\ref{fig2}), where alignment and rotation compete. We quantify the statistical properties of this turbulent regime below.\\
Our linear stability analysis (Supplementary Fig.~\ref{figs5}) yields the dependence of the most unstable eigenmodes on $\Omega$; this supports the sequence of dynamical states that we observe. Within this intermediate-chirality regime, the flow exhibits distinct vortical structures whose spatial organization changes systematically with $\Omega$, as shown in Figure~\ref{fig2}. At low $\Omega$, vortices are embedded in slowly evolving, flock-like structures, producing intense vorticity and large, segregated patches. As $\Omega$ increases, these structures fragment into a continually reorganizing population of small vortices whose sizes span a broad range of length scales.\\
Thus, an increase in the chirality first converts coherent flocking into an interface-rich vortical state and, subsequently, leads to the fragmentation of the resulting structures as the chiral turning length decreases. We quantify the morphology of the structures using scale-dependent measures. 
\subsection{Dynamic segregation accompanies the emergence of vortical flow}
\label{subsec:dyn}
We next examine the temporal evolution of the fields in the turbulent regime. Figure~\ref{fig3} shows the evolution of the density-difference field $\Delta\rho$  together with the streamlines, starting from an initially disordered configuration. At early times ($t_0$), local alignment produces coherently moving polar patches. This collective motion redistributes the two components, amplifies density inhomogeneities, and generates transient regions enriched in one or the other chiral species ($t_0+11$ to $t_0+80$).\\
As the system evolves, the density-difference field $\Delta\rho$ develops spatially heterogeneous domains with continuously changing boundaries. Meanwhile, the initially extended polar motion becomes progressively fragmented, and the orientation field loses its long-range correlations, becoming increasingly heterogeneous across the system ($t_0+80$). Localized vortical structures subsequently emerge ($t_0+130$), while the density-difference domains continuously deform, fragment, and reform.\\
At late times, the system remains strongly time-dependent, although its statistical properties become stationary. Neither the density organization nor the orientation field settles into a static configuration. Instead, dynamically segregated domains coexist with a fluctuating population of localized vortical structures, both of which continuously reorganize over time. These time-resolved configurations reveal a progression from locally aligned polar motion to dynamically segregated density domains and, ultimately, to a statistically stationary active turbulent state characterized by continuously evolving vortical structures. The full temporal evolution of the system in this regime is presented in Supplementary Movie~S1 (see Section~\ref{sec:anim}).\\
The crossover from the turbulent state to the homogeneous state occurs at lower values of $\Omega$ as $v_0$ decreases. Our linear stability analysis [Eq.~\eqref{eq:Omega_c_V0_zero} in the Supplementary Information] predicts the same qualitative dependence of the instability threshold on $v_0$ and $\Omega$. This agreement indicates that the observed crossover is consistent with the stability properties of the homogeneous state as the chiral rotation rate increases.\\
We next quantify the length-scale selection underlying the morphological changes described above, for $v_0 = 1.0$ [for  $v_0 = 0.5$, the corresponding results are discussed in the Supplementary Material].  The global density-difference order parameter $\zeta_{\Delta\rho}$ (defined in the Model and Methods Section~\ref{sec:method}) identifies the magnitude of the density segregation between the two species. For all propulsion speeds, $\zeta_{\Delta\rho}$ increases from weak chirality, reaches a maximum at intermediate $\Omega$, and decreases again at large $\Omega$ [Figure~\ref{fig4}a]. The turbulent regime is, therefore, associated with a finite window of maximal density contrast between the two components.\\
We then examine how density fluctuations vary with increasing $\Omega$ by calculating the number fluctuations $\sigma_{N}$  [for details, see the Model and Methods Section~\ref{sec:method}].  At low chirality, the enhanced number fluctuations extend across a larger range [Figure~\ref{fig4}b]; as $\Omega$ increases, this enhancement is reduced. In Figure~\ref{fig4}(c), we show log-log plots of the corresponding structure factor for number density $S_{\rho}(k)$ versus  wavevector $k$.
The peak of $S_{\rho}(k)$ occurs at small $k_{max}$ for low $\Omega$ and increases linearly  as $\Omega$ increases (inset Figure~\ref{fig4}(c)). The  Figure~\ref{fig4}(f), shows the corresponding characteristic length scale $\ell_{\rho}$, extracted from $S_{\rho}(k)$, which decreases as $\Omega^{-1}$ with increasing $\Omega$.\\
Also, $S_{\rho}(k)$ decays more slowly with increasing $k$ in the intermediate-$\Omega$ regime than in the flocking and homogeneous regimes, indicating enhanced density inhomogeneities over a broad range of length scales.\\
\begin{figure*}[!hbtp]
\centering
\includegraphics[width=\linewidth,height=0.90\textheight,keepaspectratio]{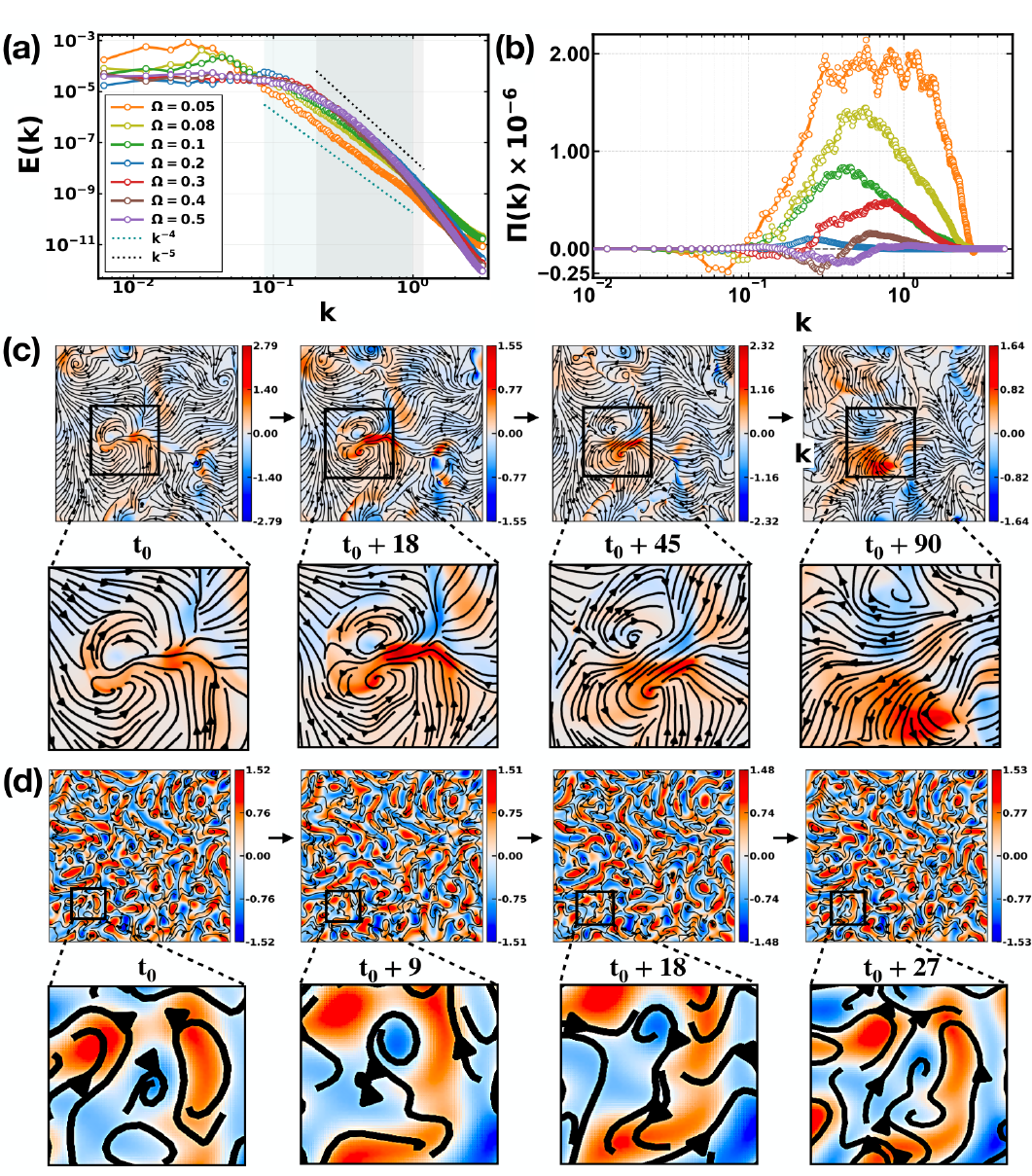}
\caption{\textbf{Kinetic energy transfer and multiscale flow organization.} \textbf{(a)} Shell-averaged kinetic-energy spectrum, $E(k)$, of the total velocity field as a function of the wavenumber $k$ for various $\Omega$ at $v_0 = 1.0$. \textbf{(b)} Cumulative spectral kinetic-energy flux, $\Pi_E(k)$ (scaled by $10^{-6}$), versus wavenumber $k$. A positive flux indicates a forward energy cascade from large coherent structures to smaller scales, which weakens at higher $\Omega$. \textbf{(c)} and \textbf{(d)}: Representative pseudocolor plots of the local density difference, $\Delta\rho$, overlaid with velocity streamlines for $\Omega = 0.05$ (\textbf{(c)}) and $\Omega = 0.5$ (\textbf{(d)}) in the nonequilibrium statistically steady state. The lower panels provide magnified views of the boxed regions, illustrating the distinct spatial flow topologies associated with a vigorous forward cascade (coherent vortex fragmentation) and a weaker, localized transfer regime.}
\label{fig5}
\end{figure*}
\begin{figure*}[htp]
\centering
\includegraphics[width=\linewidth,height=0.55\textheight,keepaspectratio]{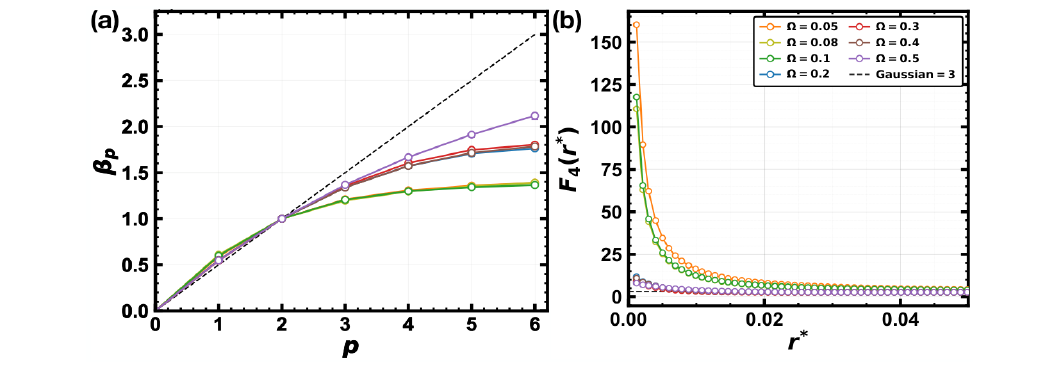}
\caption{
\textbf{Intermittency and multiscaling of the turbulent velocity field.}
\textbf{(a)} Plots of the scaling-exponent ratios $\beta_p\equiv \widehat\zeta_p/\widehat\zeta_2$ of the longitudinal velocity structure functions, as a function of $p$, the order of the moment, for different $\Omega$. The dashed black line denotes the self-similar (superscript $S$)
prediction $\beta^S_p(r)=\widehat\zeta^S_p/\widehat\zeta^S_2=p/2$. Our measured values of $\beta_p$ (indicated by circles) show a distinct nonlinear dependence
on $p$; this provides clear evidence for multiscaling. The largest departures from self-similarity occur for $\Omega=0.05$ and $0.1$. Error bars indicate the range of the values of $\beta_p$ for our fits; these error bars are obtained by varying the fitting-interval endpoints.  \textbf{(b)} Plots of the hyperflatness, $F_4(r^*)\equiv S_4/(S_2)^2$, as a function of $r^*$ for different values of $\Omega$. The sharp increase at small separations, for low $\Omega$, reveals strong small-scale intermittency; we conjecture that this is driven by localized, intense velocity gradients, which are generated at the interfaces of phase-segregated domains.}
\label{fig6}
\end{figure*}
Thus, chirality changes both the amplitude and the spatial distribution of density fluctuations. The strongest segregation occurs at intermediate values of $\Omega$, whereas progressive increases in $\Omega$ reduce the segregation length scale.\\
This contraction of density structures is mirrored by the flocking order parameter $\Phi$ [defined in the Model and Methods Section~\ref{sec:method}], which is appreciable only in the low-chirality flocking state at $v_0=1.0$ and $\Omega=0.01$; $\Phi$ remains small for the other parameters shown in Figure~\ref{fig4}d. The velocity correlations $C_{u}(r^{*})$ reveal how the residual motion is organized once system-spanning polar order is lost. Their decay becomes progressively steeper with increasing $\Omega$ [Figure~\ref{fig4}e], showing that correlated motion persists over increasingly shorter distances. Moreover, within the strongly turbulent regime, the correlation functions collapse when plotted against the scaled separation $\Omega r^{*}$ [inset, Figure~\ref{fig4}e]. This collapse again identifies $\ell_{\Omega} = v_0/\Omega$ as the relevant scale in the turbulent regime. [The curves collapse only in the parameter region where the system is turbulent. The two curves that do not collapse in the scaled plot are for large and small chirality, where we have flocking and homogeneous states, respectively.]\\
The spectral length scales independently confirm this scale selection [Figure~\ref{fig4}f]. The correlation length scales (see the Model and Methods Section~\ref{sec:method}) of the velocity field $\ell_{u}$ and the number density $\ell_{\rho}$ decrease approximately as $1/\Omega$; this is consistent with the decay of the correlation function $C_{u}(r^{*})$. By contrast, the density-difference $\ell_{\Delta \rho}$ and the vorticity $\ell_{\omega}$ scales follow Eq.~\eqref{eq:lc} in the Supplementary Information.\\
Finally, we examine how local spatial fluctuations in the velocity field change with $\Omega$. The probability distribution functions (PDFs) of the normalized Okubo-Weiss parameter  (see Material and Methods Section~\ref{sec:method}) evolve systematically with $\Omega$ [Figure~\ref{fig4}g], demonstrating that chirality changes the relative prevalence of locally rotation-dominated and strain-dominated regions. This change is accompanied by a decrease in both the effective Reynolds number and the skewness of the Okubo-Weiss distribution [Figure~\ref{fig4}h]. Thus, the reductions in the characteristic density and flow scales occur together with the weakening of large-scale advective transport, while the effective Reynolds number $\mathcal{R}e_{eff} = v_{rms}\ell_{u}/\nu$ remains of order unity, where $v_{\mathrm{rms}}$ is the root-mean-square value of the fields $\bm{U}_\pm$. Although $\bm{U}_\pm$ represents the orientation field of the two populations, its role in the convective dynamics allows it to be interpreted as a velocity-like field. Intrinsic chirality, therefore, controls the spatial scales and local velocity-gradient structures of the dynamically segregated vortical state.
\subsection{Energy spectrum and interscale flux}
\label{subsec:Ek}
We first quantify the kinetic-energy spectrum of the total velocity field, $\bm{U}=\bm{U}_{+}+\bm{U}_{-}$. The simultaneous reduction of the effective Reynolds number and the characteristic flow scales with increasing chirality raises the question of how kinetic energy is redistributed across scales in the vortical state. We address this by presenting in Figure~\ref{fig5} the shell-averaged kinetic-energy spectrum, $E(k)$, and the cumulative spectral energy flux, $\Pi_E(k)$ [defined in the Model and Methods Section~\ref{sec:method}].\\
At low $\Omega$, the turbulent state exhibits an approximately $k^{-4}$ kinetic-energy spectrum over the indicated wavenumber range [Figure~\ref{fig5}a]. This spectral form coincides with a large positive kinetic-energy flux [Figure~\ref{fig5}b]. With the convention used here, a positive flux denotes forward transfer from larger to smaller length scales (or from low to high wavenumber $k$). Thus, at low $\Omega$, the turbulent regime supports a pronounced forward cascade of the kinetic energy despite the low effective Reynolds number $\mathcal{R}e_{eff}$.\\
Increasing $\Omega$ modifies both the spectrum and the direction of energy transfer. The spectrum steepens towards a $k^{-5}$ power-law form, and the magnitude of the positive flux decreases. At sufficiently large values of $\Omega$, the flux becomes negative, indicating a crossover from a forward to an inverse cascade of energy; in the latter case, the kinetic energy is transferred preferentially from smaller to larger length scales. Chirality, therefore, does not merely reduce the strength of interscale transfer; it also reverses the cascade direction.\\
To illustrate the real-space field configurations of fields associated with the energy spectra and fluxes discussed above, we give representative pseudocolor plots of the local density difference, $\Delta\rho$, overlaid with velocity streamlines for $\Omega = 0.05$ (Figure~\ref{fig5}c) and $\Omega = 0.5$ (Figure~\ref{fig5}d), in the nonequilibrium statistically steady state [their temporal evolution provided in Supplementary Movies~S2 and S3 (see Section~\ref{sec:anim}), respectively]. The lower panels provide magnified views of the boxed regions, illustrating the distinct spatial flow topologies associated with a vigorous forward cascade (coherent vortex fragmentation) and a weaker, localized transfer regime. At $\Omega=0.05$ and $v_0=1.0$, extended density-difference domains coexist with strongly evolving vortical structures in the forward-transfer regime. In contrast, at $\Omega=0.5$, the flow becomes spatially localized and corresponds to inverse energy transfer. Furthermore, the animations illustrate how the flow organization changes with chirality, linking the reduction in the effective Reynolds number and the characteristic flow scale for the reversal of energy transfer across scales.

\subsection{Structure functions and multiscaling}
\label{subsec:sfun}
The spectral analysis reveals a chirality-dependent reversal of energy transfer, but it does not establish whether the associated velocity fluctuations follow self-similar scaling across scales. To address this, we examine the longitudinal velocity structure functions $S_p$. Given the limited scaling ranges in our DNSs [see the Supplemental Material], we employ the extended-self-similarity (ESS) procedure to obtain ratios of the exponents $\widehat{\zeta}_p$ that characterize the scaling form of the order-$p$ longitudinal velocity structure function [Figure~\ref{fig6}] and their scaling exponents [defined in the Model and Methods Section~\ref{sec:method} and the Supplemental Material].\\
The normalized exponent ratios provide a direct test of self-similarity. If the NESS were self-similar (superscript $S$), then the velocity increments would be characterized by a single scaling exponent, and the exponent ratio would be $\beta^S_p = \widehat{\zeta}^S_p/\widehat{\zeta}^S_2=p/2$ [dashed line in Figure~\ref{fig6}(a)]. We find instead that the measured ratio $\beta_p$ [indicated by circles in  Figure~\ref{fig6}(a)] is a nonlinear function of $p$; and  $\beta_p$ lies below $\beta^S_p$ for $p > 2$. This provides compelling evidence for the multiscaling of the longitudinal velocity increments. As $\Omega$ increases, the difference between $\beta_p$ and $\beta^S_p$ is enhanced, indicating that chirality modifies the relative contributions of rare, large-velocity increments to the fluctuation statistics.\\
The scale dependence of the hyperflatness provides a complementary measure of extreme velocity fluctuations [Figure~\ref{fig6}b]. At small separations, the hyperflatness is strongly enhanced at low chirality, indicating pronounced non-Gaussian velocity increments. As $\Omega$ increases, the hyperflatness decreases and approaches the Gaussian reference value, $F^G_4=3$, rapidly. Thus, chirality modifies not only the multiscaling of velocity increments but also the strength and scale dependence of extremely small-scale fluctuations.
\section{Discussion and Conclusions}
\label{sec:concl}
We have shown that a substrate-damped binary chiral active mixture supports a low-Reynolds-number vortical state that arises from the competition between local polar alignment and opposite intrinsic rotations. Alignment promotes extended polar motion and collective density transport, whereas chiral reorientation limits the persistence of this order. Between the flocking and homogeneous limits, this competition generates a statistically stationary regime in which dynamically segregated density structures coexist with continually evolving vortical flow.\\
The resulting state is characterized by a chirality-dependent organization across multiple scales. By increasing $\Omega$, we can reduce the range of velocity correlations and restrict giant number fluctuations to small observation scales.
The velocity and density length scales decrease approximately as $\Omega^{-1}$ over the fitted range. The density-difference length and vorticity are fitted by the crossover form $\ell_{\Delta\rho}^{*}=b_0/\sqrt{1+b_1\Omega^2}$. These changes occur even though the effective Reynolds number remains of order unity, demonstrating that the vortical dynamics do not require the high-inertia mechanism associated with conventional fluid turbulence~\cite{pandit2026low}.\\
Chirality also controls the spectral and statistical signatures of the flow. The kinetic-energy spectrum steepens with increasing $\Omega$; and the the cumulative energy flux indicates a change from forward to inverse transfer. The velocity increments display anomalous scaling and enhanced non-Gaussian fluctuations at small separations, establishing multiscaling and intermittency within the low-Reynolds-number active state. Thus, intrinsic rotation regulates not only the spatial extent of collective motion but also the direction of kinetic-energy transfer and the statistics of velocity fluctuations.\\
Our results identify a route to active turbulence in a momentum-nonconserving chiral mixture that does not rely on an ambient-fluid velocity field, solvent-mediated hydrodynamic interactions, or a prescribed active stress. Furthermore, we illustrate clearly how the competition between persistent polar alignment and intrinsic rotation can organize multiscale vortical dynamics in substrate-coupled active materials. Moreover, as $\Omega$ increases, we find a sequence of NESSs -- flocking at low $\Omega$, turbulence at intermediate $\Omega$, and suppression of turbulence at high $\Omega$ -- that has intriguing correspondences with the results of Ref.~\cite{reeves2021emergence}.

\section{Model and Methods}
\label{sec:method}

\subsection{Numerical simulations and initial conditions}
\label{subsec:numerics}
We integrate Eqs.~\eqref{eq:density} and ~\eqref{eqn:velocity} numerically on a two-dimensional (2D) square domain with periodic boundary conditions in both spatial directions. The domain is discretized on a uniform $(1024\times1024)$ Cartesian grid with $(\Delta x=\Delta y=1)$. Time evolution is performed using an explicit forward-Euler scheme with a time step $(\Delta t=10^{-3})$. Spatial derivatives are evaluated with second-order central finite differences, $\partial_x f_i=\frac{f_{i+1}-f_{i-1}}{2\Delta x}$ and $\partial_x^2 f_i = \frac{f_{i+1}-2f_i+f_{i-1}}{(\Delta x)^2}$,  with analogous expressions in the $y$ direction. We have verified that the chosen time step and spatial resolution yield stable dynamics and do not change the results we report for the statistically stationary observables (for the parameter ranges we consider).\\
Our simulations are initialized with a statistically homogeneous state that has small random fluctuations. For each component, the initial density field is $\rho_\pm(\mathbf r,0) = \langle\rho_\pm\rangle_{\mathbf r}+\delta\rho_\pm(\mathbf r)$, with equal mean densities $\langle\rho_\pm\rangle_{\mathbf r}=3/8$. The fluctuations $(\delta\rho_\pm)$ are drawn independently from a uniform distribution on $[-0.025,0.025]$, and their spatial mean is subtracted in each realization to ensure $\langle\rho_\pm(\mathbf r,0)\rangle_{\mathbf r}=\langle\rho_\pm\rangle_{\mathbf r}$, thereby preserving the prescribed mass of each component. The Cartesian components of the initial polar velocity fields are drawn independently from  $[-0.1,0.1]$, after which their spatial means are subtracted so that $\langle\bm{U}_\pm(\mathbf r,0)\rangle_{\mathbf r} = \mathbf 0$. This removes an imposed global polar bias while retaining fluctuations that seed local ordering.\\
We fix $(\lambda_1,\lambda_2,\lambda_3)=(0.36v_0,\,0.12v_0,\,0.12v_0)$, $\alpha_2=3.0$, $\tau=1.0$, $\rho_c=0.5$, $\mu_1=0.1, \mu_2=0.7$, and $\nu=1.0$. Each realization is evolved for $9\times10^5$ time steps. After discarding an initial transient, we evaluate all observables in the statistically stationary regime and denote steady-state time averages by $\langle\cdots\rangle_t$.

\subsection{Global polar order and spatial correlations}
\label{subsec:spacecorr}
To quantify the macroscopic collective alignment of the active mixture, we compute the global polar order parameter. For the positive species, the instantaneous velocity field order is defined as the magnitude of the spatially summed velocity vector normalized by the spatial sum of the local velocity magnitudes:
\begin{equation}
\Phi_{\pm}(t) = \frac{\left| \sum_{\bm{r}} \bm{U}_{\pm}(\mathbf{r},t) \right|}{\sum_{\mathbf{r}} |\bm{U}_{\pm}(\mathbf{r},t)|} \,.
\end{equation}
Then we define the global order parameter $\Phi$, obtained by averaging over both species. To determine the steady-state behavior as a function of the intrinsic rotation frequency $\Omega$, we average this quantity over time in the stationary regime, obtaining the steady-state order parameter $\langle \Phi \rangle_t$. In a perfectly ordered flocking state, $\langle \Phi \rangle_t \to 1$, whereas in the disordered or turbulent regimes characterized by fragmented vortical structures, $\langle \Phi \rangle_t \to 0$.\\
To characterize the spatial extent of this coherent motion, we compute the equal-time spatial velocity correlation function for both species:
\begin{equation}
C_{U_{\pm}}(r) = \langle \bm{U}_{\pm}(\mathbf{r}_0, t) \cdot \bm{U}_{\pm}(\mathbf{r} + \mathbf{r}_0, t) \rangle_{\mathbf{r}_0, t} ,
\end{equation}
where the average is taken over all directions, reference positions $\mathbf{r}_0$, and over time in the steady state. We also define the mean correlation $C_{U}({r}) = \frac{1}{2}(C_{U_{+}} + C_{U_{-}})$. The decay of $C_{U}({r})$ with separation distance $r = |\mathbf{r}|$ provides a direct measure of the characteristic length scale of the coherently moving domains; a slow decay indicates extended flocking, whereas a rapid decay signals the chirality-induced fragmentation of the flow into localized vortices.
\subsection{Dynamic segregation and local density fluctuations}
The density-difference field quantifies the segregation of the two chiral species, $\Delta \rho(\mathbf{r},t) = \rho_+(\mathbf{r},t) - \rho_-(\mathbf{r},t)$. To measure the macroscopic extent of this phase segregation, we define the global density-difference order parameter:
\begin{equation}
\zeta_{\Delta \rho} = \left\langle \frac{1}{N_{\text{lat}}} \sum_{\mathbf{r}} |\Delta\rho(\mathbf{r},t)| \right\rangle_t\,,
\end{equation}
where $N_{\text{lat}} = L^2$ is the total number of lattice points; $\zeta_{\Delta \rho}$ assumes its maximal value when the two species are completely separated and approaches zero in a perfectly mixed, homogeneous state.\\
To characterize the spatial organization of the segregated domains, we compute the static structure factor of the density field $\rho_{\pm}(\mathbf{r},t)$. The discrete shell-averaged density structure factor is defined as:
\begin{equation}
S_{\rho_{\pm}}(k) = \left\langle \frac{1}{2} \sum_{k - 1/2 \le |\mathbf{k}'| < k + 1/2} |\tilde{\rho}_{\pm}(\mathbf{k}',t)|^2 \right\rangle_t ,
\end{equation}
where $\tilde{\rho}_{\pm}(\mathbf{k},t)$ is the two-dimensional spatial Fourier transform of the mean-subtracted density field, $\rho_{\pm}(\mathbf{r},t) - \langle \rho_{\pm} \rangle$. $S_{\rho}(k)$ is obtained by averaging over both species. The behavior of $S_{\rho}(k)$ at low wavenumbers (small $k$) provides a direct measure of the extent of large-scale density segregation.\\
To quantify density inhomogeneities and collective transport across scales, we measure the fluctuations of the local density in square subcells of linear size $b$. For a subcell containing an instantaneous local number density $N$, we compute the standard deviation of the number of particles over time in the steady state:
\begin{equation}
\sigma_N = \sqrt{\langle N^2 \rangle_t - \langle N \rangle_t^2}.
\end{equation}
We compute this standard deviation for the average species density $N = (\rho_+ + \rho_-)/2$. The standard deviation scales with the mean particle number as $\sigma_N \propto \langle N \rangle^\beta$. For normal equilibrium systems, $\beta = 0.5$, reflecting the classic $\sqrt{\langle N \rangle}$ law. However, in our system, we measure an exponent of $\beta \simeq 1$ in the turbulent regime, which is the defining signature of giant number fluctuations resulting from collective advection in active matter.
\subsection{Flow topology and the Okubo-Weiss parameter}
To distinguish between rotation-dominated and strain-dominated regions within the turbulent flow, we calculate the local Okubo-Weiss parameter for the total velocity field $\bm{U}(\mathbf{r}) = \bm{U}_+({\mathbf{r}}) + \bm{U}_-({\mathbf{r}})$ \cite{okubo1970horizontal,weiss1991dynamics}:
\begin{equation}
\Lambda(\mathbf{r}) = \frac{1}{8} \left[ \omega^2(\mathbf{r}) - \Sigma^2(\mathbf{r}) \right],
\end{equation}
where $\mathbf{r} = (x, y)$ and $\omega (\mathbf{r}) = \nabla \times \bm{U}(\mathbf{r})$ is the vorticity, and $\Sigma^2 = \mathcal{S}_1^2 + \mathcal{S}_2^2$ represents the flow deformation, with the strain invariants defined as $\mathcal{S}_1 = \partial_x U_x - \partial_y U_y$ and $\mathcal{S}_2 = \partial_x U_y + \partial_y U_x$. Positive values of $\Lambda$ correspond to vortical regions; and negative values indicate strain-dominated interfaces. The asymmetry of the flow topology is quantified by the skewness of the probability distribution
function of the Okubo-Weiss parameter, namely,
\begin{equation}
\Lambda_{\mathrm{sk}} = \frac{\langle (\Lambda - \langle \Lambda \rangle)^3 \rangle}{\langle (\Lambda - \langle \Lambda \rangle)^2 \rangle^{3/2}}.
\end{equation}

\subsection*{Spectral analysis and characteristic length scales}
To extract the characteristic length scales of the coherent structures, we compute the isotropic structure factors and spectra in Fourier space. For any continuous real-space field $f(\mathbf{r},t) \in \{\bm{U}_{\pm}, \rho_{\pm}, \Delta\rho, \omega\}$, we first define its two-dimensional spatial Fourier transform as:
\begin{equation}
\tilde{f}(\mathbf{k},t) = \int d^2r \, e^{-i\mathbf{k} \cdot \mathbf{r}} f(\mathbf{r},t).
\end{equation}
Using these transformed fields, we define the discrete shell-averaged spectrum for the discrete wavenumbers $k = |\mathbf{k}|$ on the simulation lattice:
\begin{equation}
S_f(k) = \left\langle \frac{1}{2} \sum_{k - 1/2 \le |\mathbf{k}'| < k + 1/2} |\tilde{f}(\mathbf{k}',t)|^2 \right\rangle_t,
\end{equation}
where the temporal average $\langle \cdots \rangle_t$ is taken over the non-equilibrium steady state. For the density $\rho$ and velocity $\bm{U}$, the structure factors are obtained by averaging over both species. The shell-averaged kinetic energy spectrum of the total macroscopic flow is specifically given by $E(k) = S_{\bm{U}}(k)$, where $\bm{U}(\mathbf{r}) = \bm{U}_+(x,y) + \bm{U}_-(x,y)$.

From these spectra, the characteristic spectral length scale for each field is calculated as the inverse of the mean wavenumber, weighted by the spectral density:
\begin{equation}
\ell_f = \frac{\sum_k S_f(k)}{\sum_k k \, S_f(k)}.
\end{equation}
This quantity $\ell_f$ provides a robust measure of the dominant spatial size of the structures (e.g., vortices or segregated density patches) carrying the majority of the fluctuation variance or kinetic energy.

\subsection{Spectral kinetic energy flux}
The cumulative spectral energy flux $\Pi_E(k)$ quantifies the transfer of kinetic energy across spatial scales \cite{frisch1995turbulence,boffetta2010evidence}. We compute this by isolating the nonlinear advection of vorticity
$N_\omega(\mathbf{r},t) = \bm{X}(\mathbf{r},t) \cdot \nabla \omega(\mathbf{r},t)$, where $\bm{X}(\mathbf{r},t) = \nabla \times (\psi(\mathbf{r},t) \hat{\mathbf{z}})$ is the solenoidal velocity component derived from the streamfunction  and
$\psi(\mathbf{r},t)$ is the real-space streamfunction.  Since $\omega=-\nabla^2\psi$, its Fourier coefficients satisfy
$\tilde{\psi}(\mathbf{k},t)
=\tilde{\omega}(\mathbf{k},t)/k^2$ for $k>0$,
with $\tilde{\psi}(\mathbf{0},t)=0$.
Here, tildes denote discrete Fourier coefficients normalized by the number of grid points $N_xN_y$.
In Fourier space, the modal kinetic-energy transfer is strictly defined as:
\begin{equation}
T_E(\mathbf{k},t) = -\operatorname{Re} \left[ \tilde{\psi}^*(\mathbf{k},t) \, \tilde{N}_\omega(\mathbf{k},t) \right],
\end{equation}
where the asterisk denotes complex conjugation. We apply a $2/3$ de-aliasing mask to the Fourier modes to prevent high-wavenumber spectral blocking. The isotropic shell transfer $T_E(k,t)$ is obtained by summing $T_E(\mathbf{k},t)$ over all wavevectors $\mathbf{k}$ within a wavenumber shell $k$. The steady-state cumulative energy flux is then computed by integrating the transfer from the largest scales up to wavenumber $k$:
\begin{equation}
\Pi_E(k) = - \sum_{q \le k} \langle T_E(q,t) \rangle_t.
\end{equation}
We quantify the scale-dependent transfer associated with nonlinear vorticity advection through the cumulative spectral flux $\Pi_E(k)$. With our sign convention, positive values indicate forward transfer, whereas negative values indicate inverse transfer \cite{boffetta2007energy,kraichnan1967inertial}.

\subsection{Structure functions and multiscaling}
We calculate absolute longitudinal structure functions of the total velocity field,
$\mathbf{U}(\mathbf{x},t)=\mathbf{U}^{+}(\mathbf{x},t) +\mathbf{U}^{-}(\mathbf{x},t)$. The longitudinal velocity increment is
\begin{equation}
\delta U_{\parallel}(\mathbf{x},\mathbf{r},t)
=\bigl[\mathbf{U}(\mathbf{x}+\mathbf{r},t)
-\mathbf{U}(\mathbf{x},t)\bigr]\cdot\widehat{\mathbf{r}},
\label{eq:methods_longitudinal_increment}
\end{equation}
where $r=|\mathbf{r}|$ and $\widehat{\mathbf{r}}=\mathbf{r}/r$. The order-$p$ structure function is
\begin{equation}
S_p(r)=\left\langle
\left|\delta U_{\parallel}(\mathbf{x},\mathbf{r},t)\right|^p
\right\rangle,\qquad p=1,\ldots,6.
\label{eq:methods_structure_functions}
\end{equation}
The average includes spatial positions, separation vectors within each radial bin, and sampled times in the statistically stationary regime. We use normalized separations $r^*=r/L$, where $L$ is the linear system size. Because direct power-law intervals in $r$ are limited, we estimate relative scaling exponents using extended self-similarity (ESS)~\cite{kiran2025onset}. For each $\Omega$, we perform a weighted linear fit
\begin{equation}
\log S_p(r)=C_p+\beta_p\log S_2(r),
\qquad \beta_p\equiv \widehat\zeta_p/\widehat\zeta_2,
\label{eq:methods_ess_fit}
\end{equation}
where $C_p$ is an intercept. The fitting interval is chosen separately for each $\Omega$ and held fixed across $p=1,\ldots,6$. Fits use trapezoidal weights in $\log r$. Over the same interval, we estimate the effective second-order slope from
\begin{equation}
\log S_2(r^*)=A_2+\widehat{\zeta}_2\log r^*,
\label{eq:methods_second_order_fit}
\end{equation}
where $A_2$ is an intercept.

We quantify non-Gaussian velocity increments using the fourth-order flatness, also termed hyperflatness,
\begin{equation}
F_4(r)=\frac{S_4(r)}{[S_2(r)]^2},
\label{eq:methods_flatness}
\end{equation}
whose value is $3$ for zero-mean Gaussian increments. The structure-function results and all associated plots are presented in the Supplementary Information.

\section{Movies}\label{sec:anim}

\textbf{Movie S1}:Temporal evolution
of the system.\\ \textit{Link:} \textcolor{blue}{
\url{https://drive.google.com/file/d/1CW30eNDgdBYQW2Gos22MW0mkphJf3Gxy/view?usp=sharing}}.

\textbf{Movie S2}: Forward cascade.\\  \textit{Link:} \textcolor{blue}{
\url{https://drive.google.com/file/d/1za7ULXjQjAg8vhht4oGPe903rdRVEt1b/view?usp=sharing}}.

\textbf{Movie S3}: Inverse cascade. \\ \textit{Link:} \textcolor{blue}{
\url{https://drive.google.com/file/d/1sxxrgalqYOj0H3jZU3hELD00DkkrKtLW/view?usp=sharing}}.

\section*{Acknowledgments}

D.K and S.M. gratefully acknowledge the support and resources provided by the PARAM Shivay Facility under the National Supercomputing Mission, Government of India, at the Indian Institute of Technology (BHU), Varanasi. S.M. acknowledges financial support from DST, SERB (INDIA), Project No.: CRG/2021/006945, MTR/2021/000438, and ANRF grant numbered ANRF/ARG/2025/008220/PS. D.K. acknowledges financial support from UGC, India. \textcolor{black}{BM and RP thank  the Anusandhan National Research Foundation (ANRF), the Science and Engineering Research Board (SERB), and the National Supercomputing Mission (NSM), India, for support,  and the Supercomputer Education and Research Centre (IISc), for computational resources.}

\clearpage
\onecolumngrid
\setcounter{section}{0}
\setcounter{subsection}{0}
\setcounter{subsubsection}{0}
\setcounter{equation}{0}
\setcounter{figure}{0}
\setcounter{table}{0}
\renewcommand{\thesection}{S\arabic{section}}
\renewcommand{\theequation}{S\arabic{equation}}
\renewcommand{\thefigure}{S\arabic{figure}}
\renewcommand{\thetable}{S\arabic{table}}

\renewcommand{\theHsection}{supp.\arabic{section}}
\renewcommand{\theHsubsection}{supp.\arabic{section}.\arabic{subsection}}
\renewcommand{\theHsubsubsection}{supp.\arabic{section}.\arabic{subsection}.\arabic{subsubsection}}
\renewcommand{\theHequation}{supp.\arabic{equation}}
\renewcommand{\theHfigure}{supp.\arabic{figure}}
\renewcommand{\theHtable}{supp.\arabic{table}}
\setlength{\parindent}{0pt}
\setlength{\parskip}{0.75\baselineskip}
\allowdisplaybreaks[1]
\raggedbottom

{\setlength{\parskip}{0pt}\centering
\large\bfseries Supplementary Information\par}
\vspace{3pt}

\section{Additional results at reduced self-propulsion, \texorpdfstring{$v_0=0.5$}{v0=0.5}}
Supplementary Figures~\ref{figs1}-\ref{figs3} extend the analysis of the main text at reduced self-propulsion, $v_0=0.5$. The chirality-dependent reorganization of the flow remains evident, although several scaling signatures are modified relative to the $v_0=1.0$ case.

\subsection{Number fluctuations, spatial correlations and flow statistics}
\begin{figure}[htbp]
\centering
\includegraphics[width=\linewidth,height=0.55\textheight,keepaspectratio]{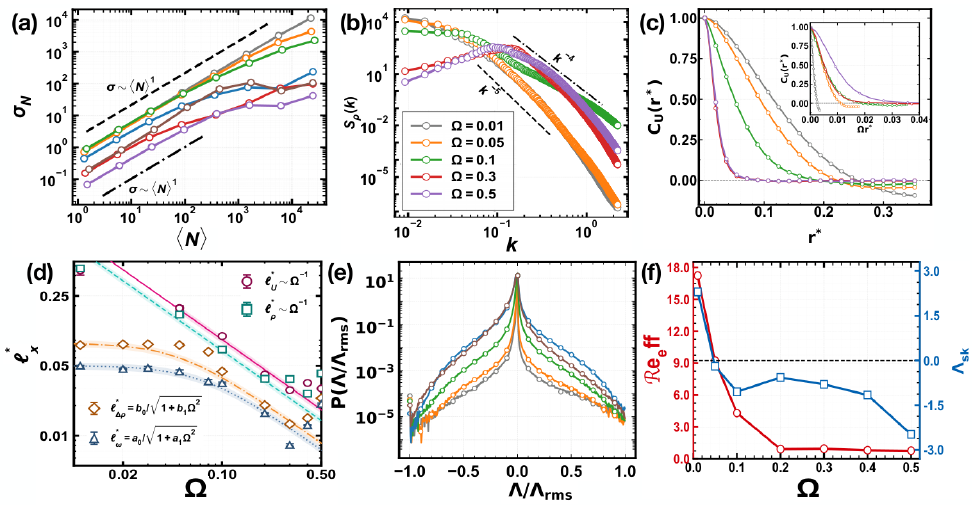}
\caption{\textbf{Chirality-dependent fluctuation and flow statistics at $v_0=0.5$.}
\textbf{(a)}, Giant number fluctuations, $\sigma_N$, as a function of the mean subcell particle number, $\langle N\rangle$, for different $\Omega$.
 \textbf{(b)}, Shell-averaged positive-species density structure factor, $S_{\rho}(k)$, as a function of $k$. \textbf{(c)}, Equal-time velocity correlation function $C_{U}(r^{*})$; \textit{inset}: the same data plotted against $(\Omega r^{*})$. \textbf{(d)}, Characteristic spectral length scales $\ell_{U}^*$, $\ell_{\rho}^* \sim \Omega^{-1}$ and $\ell_{\Delta\rho}^* \sim b_0/ \sqrt{1+b_1\Omega^2}$, whereas $\ell_{\omega}^*\sim a_0/ \sqrt{1+a_1\Omega^2}$; lines indicate the fitted scaling behaviors. \textbf{(e)}, Probability distributions of the normalized Okubo-Weiss parameter, $\Lambda/\Lambda_{\mathrm{rms}}$, for different $\Omega$. \textbf{(f)}, Effective Reynolds number, $\mathcal{R}e_{\rm eff}$ (red, left axis), and Okubo-Weiss skewness, $\Lambda_{\rm sk}$ (blue, right axis), versus $\Omega$.}
\label{figs1}
\end{figure}

Supplementary Figure~\ref{figs1} shows that increasing $\Omega$ progressively restricts number fluctuations and shortens the spatial range of velocity correlations. The density structure factor correspondingly shifts towards larger wavenumbers, consistent with the reduction of the characteristic density scales. One exception is the $\Omega=0.1$ spectrum, whose fitted decay is shallower than the approximate $k^{-4}$ reference behavior observed at $v_0=1.0$. Likewise, the rescaled velocity correlations do not collapse completely, indicating that the correlation range at reduced self-propulsion is not governed by a single $\Omega^{-1}$ scale. The velocity, density, and density-difference spectral lengths approximately decrease with $\Omega$, whereas the weaker vorticity-length dependence is less clearly resolved. The local velocity-gradient statistics and the effective Reynolds number retain their systematic evolution with chirality.
\FloatBarrier

\subsection{Energy spectra and spectral transfer}
The spectral transfer at reduced self-propulsion is shown in Supplementary Figure~\ref{figs2}. The kinetic-energy spectrum remains chirality-dependent, and the largest positive cumulative flux occurs at low $\Omega$, demonstrating persistent forward transfer. In contrast to the $v_0=1.0$ case, the flux does not become negative over the chirality range considered here. Thus, lowering the self-propulsion weakens the chirality-driven transfer reversal while preserving the downscale transfer characteristic of the low-chirality vortical regime.

\begin{figure}[htbp]
\centering
\includegraphics[width=\linewidth,height=0.55\textheight,keepaspectratio]{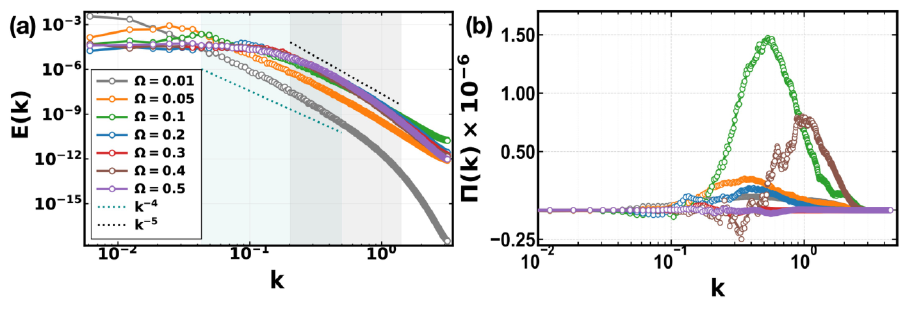}
\caption{\textbf{Energy spectra and spectral transfer at $v_0=0.5$.}
\textbf{(a)}, Shell-averaged kinetic-energy spectra, $E(k)$, versus $k/\Omega$ for different $\Omega$; dotted and dashed lines indicate the reference scalings $k^{-4}$ and $k^{-5}$, respectively. \textbf{(b)}, Cumulative longitudinal kinetic-energy flux, $\Pi(k)$, versus wavenumber $k$.}
\label{figs2}
\end{figure}
\FloatBarrier

\subsection{Structure functions and intermittency}
\begin{figure}[htbp]
\centering
\includegraphics[width=\linewidth,height=0.55\textheight,keepaspectratio]{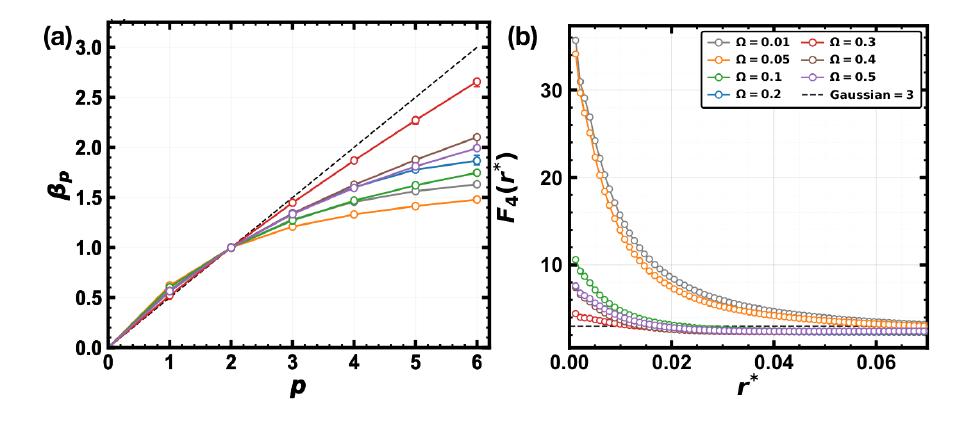}
\caption{\textbf{Intermittency and multiscaling of the turbulent velocity field.}
\textbf{(a)}, Longitudinal velocity-structure-function exponent ratios, $\beta_p\equiv \widehat\zeta_p/\widehat\zeta_2$ , versus moment order $p$. \textbf{(b)}, Hyperflatness of longitudinal velocity increments versus $r^{*}$; the dashed line denotes the Gaussian reference value, $F_4=3$.}
\label{figs3}
\end{figure}
\FloatBarrier
Figure~\ref{figs3} presents the relative scaling exponents and hyperflatness at $v_0=0.5$, evaluated using the definitions and fitting procedure given in the Materials and Methods section of the main manuscript. The exponent ratios in Figure~\ref{figs3}(a) depend nonlinearly on the moment order $p$ and fall below the self-similar reference $p/2$ for $p>2$, supporting relative multiscaling over the analyzed separation intervals. The departures depend on $\Omega$ without a simple monotonic trend. Figure~\ref{figs3}(b) shows enhanced hyperflatness at small separations, particularly at low $\Omega$. Its increase above the Gaussian reference value of $3$ indicates a substantial contribution from rare, large velocity
increments and is consistent with intermittent fluctuations. At larger separations, the hyperflatness approaches the Gaussian reference value. Thus, reducing the self-propulsion to $v_0=0.5$ preserves signatures of relative multiscaling and non-Gaussian small-scale fluctuations.

\section{Compensated structure functions}
\begin{figure}[htbp]
\centering
\includegraphics[width=\linewidth,height=0.55\textheight,keepaspectratio]{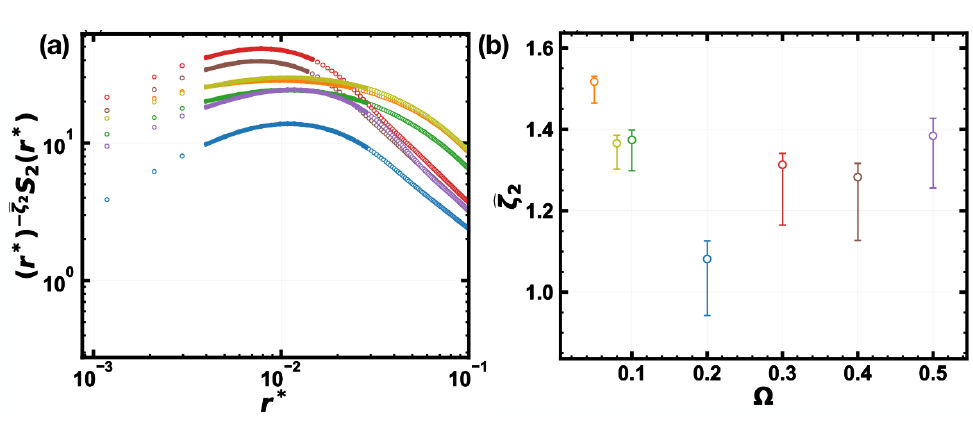}
\caption{\textbf{Second-order longitudinal velocity structure functions at $v_0=1.0$.} \textbf{(a)}, Compensated structure functions, $(r^*)^{-\widehat{\zeta}_2}S_2(r^*)$, versus normalized separation $r^*=r/L$, where $L$ is the linear system size. Thick line segments mark the fitting intervals. \textbf{(b)}, Effective second-order slopes $\widehat{\zeta}_2$ versus $\Omega$, obtained from log-log fits of $S_2(r^*)\propto(r^*)^{\widehat{\zeta}_2}$
over the marked intervals.}
\label{figs4}
\end{figure}
\FloatBarrier
Figure~\ref{figs4}(a) shows the compensated functions $(r^*)^{-\widehat{\zeta}_2}S_2(r^*)$, with thick segments marking the fitting intervals. The effective slopes $\widehat{\zeta}_2$ vary non-monotonically with $\Omega$ and lie approximately between $1.1$ and $1.5$ [Figure~\ref{figs4}(b)]. The compensation displays the quality and limited extent of the second-order fits~\cite{benzi1993extended}. These slopes should be interpreted as finite-interval estimates. In particular, the usual spectral argument relating $E(k)\propto k^{-\delta}$ to $\zeta_2=\delta-1$ requires $1<\delta<3$ and cannot be applied to the steeper, approximately $k^{-4}$ and $k^{-5}$ spectra observed here~\cite{kiran2025onset}. For finite velocity-gradient variance, the asymptotic small-separation behavior is instead $S_2(r)\propto r^2$. The measured slopes therefore need not equal either $2$ or $\delta-1$ over the fitted intervals.

\section{Linear stability of homogeneous states}
We analyze the linear stability of the spatially homogeneous states~\cite{bertin2009hydrodynamic}. The two species have densities $\rho_\pm(\mathbf r,t)$, velocity fields $\bm{U}_\pm(\mathbf r,t)$, and opposite intrinsic rotation frequencies $\Omega_\pm=\pm\Omega$. The self-propulsion speed is denoted by $v_0$, while $\mu_1$ and $\nu$ are the density and velocity diffusivities, respectively. The inter-species velocity coupling is $\mu_2$. Perturbations are written as normal modes $\delta X(\mathbf r,t)=\{\delta \rho_\pm,\delta v_\pm\}$,
\begin{equation}
\delta X(\mathbf r,t) = \delta X_{\mathbf q}\,e^{\lambda t + i\mathbf q\cdot\mathbf r},
\label{eq:ansatz}
\end{equation}
with wavevector $\mathbf q=(q_x,q_y)$, $q=|\mathbf q|$, and $\lambda$ growth rate. A homogeneous state is linearly unstable if
$\max_j \operatorname{Re}\lambda_j(\mathbf q)>0$
for some finite wavenumber $q$.

\subsection{Homogeneous disordered state}
We first consider the homogeneous disordered state,
$\rho_+=\rho_-=\bar\rho$, $\bm{U}_+=\bm{U}_-=\mathbf 0$.

Writing $\rho_\pm=\bar\rho+\delta\rho_\pm$, $\bm{U}_\pm=\delta\bm{U}_\pm=(\delta u_\pm,\delta v_\pm)$ and retaining terms linear in the perturbations gives
\begin{align}
\partial_t\delta\rho_\pm &= -v_0\bar\rho\,\nabla\!\cdot\!\delta\bm{U}_\pm + \mu_1\nabla^2\delta\rho_\pm, \label{eq:s1}\\
\partial_t\delta\bm{U}_\pm &= \alpha_b\,\delta\bm{U}_\pm - v_0\nabla\delta\rho_\pm + \Omega_\pm\hat{\mathbf z}\times\delta\bm{U}_\pm + \mu_2\bar\rho\,\delta\bm{U}_\mp + \nu\nabla^2\delta\bm{U}_\pm, \label{eq:s2}
\end{align}
with $\alpha_b=\alpha_0(2\bar\rho)=\tau^{-1}(2\bar\rho/\rho_c-1)$.
As we have seen in the main text, the relevant fields are the density difference between the two species $\Delta \rho$ and the vorticity $\omega$. Hence, we first write reduced equations for $\Delta \rho$ and $\omega$.
\subsubsection{Effective density--vorticity reduction}
The full linearized Eq.~\eqref{eq:s1} and~\eqref{eq:s2} couple the density and velocity fluctuations of the two oppositely rotating species. To isolate the long-wavelength mechanism relevant to the finite-wavenumber instability, we project these equations onto the density-difference $(\rho_d)$ and sum-vorticity modes,
\begin{equation}
\begin{aligned}
\rho_d&=\delta\rho_+-\delta\rho_-,\\
\theta_d&=\nabla\cdot(\delta\bm{U}_+-\delta\bm{U}_-),\\
\omega_s&=\left[\nabla\times(\delta\bm{U}_++\delta\bm{U}_-)\right]_z.
\end{aligned}
\label{eq:reduced_variables}
\end{equation}
Taking the difference of the density $\partial_t\rho_d$ Eq.~\eqref{eq:s1}, the divergence of the difference-velocity $\partial_t\theta_d$ Eq.~\eqref{eq:s2}, and the curl of the sum-velocity $\partial_t\omega_s$ Eq.~\eqref{eq:s2} gives
\begin{align}
\partial_t\rho_d &=
-v_0\bar\rho\,\theta_d+\mu_1\nabla^2\rho_d, \label{eq:rho_d}\\
\partial_t\theta_d &=
-v_0\nabla^2\rho_d
+A_d\theta_d-\Omega\omega_s+\nu\nabla^2\theta_d,\label{eq:theta_d}\\
\partial_t\omega_s &=
\Omega\theta_d+A_s\omega_s+\nu\nabla^2\omega_s, \label{eq:omega_s}
\end{align}
where $A_d=\alpha_b-\mu_2\bar\rho$,
 and $A_s=\alpha_b+\mu_2\bar\rho$.
The distinct signs of the coupling in $A_d$ and $A_s$ arise from the difference and sum combinations of the two velocity fields.

In the long-wavelength adiabatic limit, \(\theta_d\) is treated as a slaved compressional mode. Setting \(\partial_t\theta_d\simeq0\) and neglecting its diffusive correction in  Eq.~\eqref{eq:theta_d} yields $\theta_d\simeq
\frac{\Omega\omega_s+v_0\nabla^2\rho_d}{A_d}$.

Substituting in Eqs.~\eqref{eq:rho_d} and ~\eqref{eq:omega_s} gives the effective coupled two-field equations
\begin{align}
\partial_t\rho_d &=
\left(\mu_1-\frac{v_0^2\bar\rho}{A_d}\right)
\nabla^2\rho_d
-\frac{v_0\bar\rho\Omega}{A_d}\omega_s, \label{eq:rho_eff}\\
\partial_t\omega_s &=
\frac{v_0\Omega}{A_d}\nabla^2\rho_d
+\left(A_s+\frac{\Omega^2}{A_d}\right)\omega_s
+\nu\nabla^2\omega_s. \label{eq:omega_eff}
\end{align}
The coupling terms in Eqs.~\eqref{eq:rho_eff} and \eqref{eq:omega_eff} scale as $v_0\Omega$. Thus, self-propulsion and chirality act jointly to couple density-difference fluctuations to vorticity.

For a Fourier mode of wave number $q$, Eqs.~\eqref{eq:rho_eff} and \eqref{eq:omega_eff} become
\begin{equation}
\lambda
\begin{pmatrix}
\rho_d\\
\omega_s
\end{pmatrix}
=
\mathsf M_{\rm eff}(q)
\begin{pmatrix}
\rho_d\\
\omega_s
\end{pmatrix},
\end{equation}
with
\begin{equation}
\mathsf M_{\rm eff}(q)=
\begin{pmatrix}
\left(
\dfrac{v_0^2\bar\rho}{A_d}-\mu_1
\right)q^2
&
-\dfrac{v_0\bar\rho\Omega}{A_d}
\\[7pt]
-\dfrac{v_0\Omega q^2}{A_d}
&
A_s+\dfrac{\Omega^2}{A_d}-\nu q^2
\end{pmatrix}.
\end{equation}

The stationary neutral boundary is determined by the condition that one eigenvalue vanishes; hence, $\det\mathsf{M}_{\rm eff}(q_c)=0$.

For $q_c\neq0$, this condition reduces to
\begin{equation}
\left.
\begin{aligned}
&\left(\frac{v_0^2\bar\rho}{A_d}-\mu_1\right)
\left(A_s+\frac{\Omega^2}{A_d}-\nu q_c^2\right)
= \frac{v_0^2\bar\rho\,\Omega^2}{A_d^2}, \\[0.75ex]
&\text{and hence} \\[0.75ex]
&q_c^2(\Omega,v_0)
= \frac{A_s}{\nu}
- \frac{\mu_1 \Omega^2}{\nu \left(v_0^2\bar\rho-\mu_1A_d\right)}.
\end{aligned}
\right\}
\label{eq:qc_eff}
\end{equation}

From the above condition, Eq.~\eqref{eq:qc_eff} as well as Eq. \eqref{eq:rho_eff}, we find that for the condition $v_0^2 \bar{\rho} > \mu_1 A_d$, the effective diffusion for the density difference becomes negative and makes the homogeneous state more unstable. On decreasing $v_0$ the instability weakens, and for $v_0^2 \bar \rho < \mu_1 A_d$, the $q_c$ increases with increasing $\Omega$ for fixed $v_0$. Hence, the effective length
\begin{equation}
\boxed{
l_c(\Omega) \sim \frac{1}{q_c} \sim \frac{a_0}{[{1+a_1 \Omega^2}]^{1/2}}}
\label{eq:lc}
\end{equation}
where $a_0$ and $a_1$ are constants that depend on $(A_d, A_s, \nu, v_0, \bar{\rho}, \mu_1)$.

\subsection{Homogeneous polar state}
We next consider perturbations about a spatially homogeneous polar reference state of Eqs.~(1) and (2) of the main manuscript. We write the local densities and polar fields as
\begin{equation}
\begin{aligned}
\rho_\pm&=\rho_0+\delta\rho_\pm,\qquad\bm{U}_\pm=\bm{U}_0+\delta\bm{U}_\pm,\\
\bm{U}_0&=V_0\hat{\mathbf x},\qquad\delta\bm{U}_\pm=(\delta u_\pm,\delta v_\pm).
\end{aligned}
\end{equation}
and expand $\alpha_0(\rho)\simeq\alpha_b+\alpha_b'(\delta\rho_++\delta\rho_-)$ with $\alpha_b=\alpha_0(2\rho_0)$, $\alpha_b'=1/(\tau\rho_c)$. In the homogeneous limit, spatial gradients vanish, and the velocity equations become
\begin{equation}
\left.
\begin{aligned}
\partial_t \bm{U}_+
&= A\bm{U}_+
+ \Omega\hat{\mathbf{z}}\times\bm{U}_+
+ \mu_2\rho_+\bm{U}_-, \\
\partial_t \bm{U}_-
&= A\bm{U}_-
- \Omega\hat{\mathbf{z}}\times\bm{U}_-
+ \mu_2\rho_-\bm{U}_+,
\end{aligned}
\right\}
\label{eq:homogeneous_velocity_balance}
\end{equation}

where $A= \alpha_0(\rho_+ + \rho_-)-\alpha_2\left|\bm{U}_+ + \bm{U}_-\right|^2.$ Taking scalar products with $\rho_-\bm{U}_+$ and $\rho_+\bm{U}_-$, respectively, eliminates the chiral terms because $\bm{U}_\pm\cdot\left(\hat{\mathbf{z}}\times\bm{U}_\pm\right)=0$.
Imposing $\partial_t|\bm{U}_\pm|^2=0$ at the reference for the amplitude balance gives
$0= A\rho_-|\bm{U}_+|^2 +\mu_2\rho_+\rho_-\bm{U}_+\cdot\bm{U}_-,$ and $
0= A\rho_+|\bm{U}_-|^2
+ \mu_2\rho_+\rho_- \bm{U}_+\cdot\bm{U}_-$ respectively.

Subtracting these equations cancels the interspecies terms and yields
\[
A\left(\rho_-|\bm{U}_+|^2- \rho_+|\bm{U}_-|^2\right)=0.
\]

For $\rho_+=\rho_-=\rho_0$ and
$\bm{U}_{0+}=\bm{U}_{0-}=V_0\hat{\mathbf{x}}$,
this difference is an identity and does not determine $A$.
We therefore use either of the individual projected equations. Since
$\left|\bm{U}_{0+}+\bm{U}_{0-}\right|^2=4V_0^2,$ and $\bm{U}_{0+}\cdot\bm{U}_{0-}=V_0^2,$

Substitution gives $0=\rho_0V_0^2
\left(\alpha_b-4\alpha_2V_0^2+\mu_2\rho_0\right),$
where $\alpha_b=\alpha_0(2\rho_0)$.

For $\rho_0>0$ and $V_0\neq0$, dividing by $\rho_0V_0^2$ yields
\begin{equation}
\alpha_b-4\alpha_2V_0^2+\mu_2\rho_0=0.
\label{eq:s12}
\end{equation}

\begin{figure}[htbp]
\centering
\includegraphics[width=\linewidth,height=0.55\textheight,keepaspectratio]{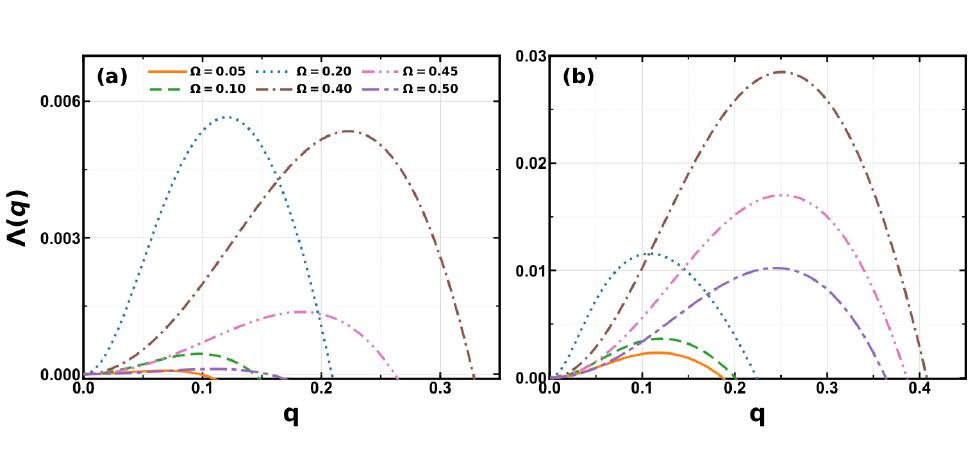}
\caption{\textbf{Chirality-dependent growth rates of perturbations about the homogeneous polar state.} Growth rate $\Lambda(q)$ as a function of longitudinal wavenumber $q$ for $\Omega=0.05,\,0.10,\,0.20,\,0.40,\,0.45$, and $0.50$, as indicated. \textbf{(a),(b)}, Results for $v_0=0.5$ and $v_0=1.0$, respectively. Positive values of $\Lambda$ identify unstable finite-wavenumber modes. Both the maximum growth rate and the extent of the unstable wavenumber band vary non-monotonically with chirality, with the largest growth rates occurring at intermediate $\Omega$. The instability is substantially stronger for $v_0=1.0$ than for $v_0=0.5$.}
\label{figs5}
\end{figure}

Equation~\eqref{eq:s12} gives the mean-field amplitude $V_0$. The linearized equations for the perturbations $\delta u_{\pm}$, $\delta v_{\pm}$, and $\delta\rho_{\pm}$ are

\begin{align}
\partial_t\delta u_\pm + \lambda_1V_0\partial_x\delta u_\pm &= \alpha_b\delta u_\pm + \alpha_b'V_0(\delta\rho_++\delta\rho_-) - 8\alpha_2V_0^2\delta u_\pm - 4\alpha_2V_0^2\delta u_\mp\notag\\
&\quad - v_0\partial_x\delta\rho_\pm + \lambda_2V_0(\partial_x\delta u_\pm+\partial_y\delta v_\pm) + 2\lambda_3V_0\partial_x\delta u_\pm\notag\\
&\quad - \beta\Omega\delta v_\pm + \mu_2\rho_0\delta u_\mp + \mu_2V_0\delta\rho_\pm + \nu\nabla^2\delta u_\pm, \label{eq:s13}\\
\partial_t\delta v_\pm + \lambda_1V_0\partial_x\delta v_\pm &= \alpha_b\delta v_\pm - 4\alpha_2V_0^2\delta v_\pm - v_0\partial_y\delta\rho_\pm + 2\lambda_3V_0\partial_y\delta u_\pm\notag\\
&\quad + \beta\Omega\delta u_\pm + \mu_2\rho_0\delta v_\mp + \nu\nabla^2\delta v_\pm, \label{eq:s14}\\
\partial_t\delta\rho_\pm &= -v_0V_0\partial_x\delta\rho_\pm - v_0\rho_0(\partial_x\delta u_\pm+\partial_y\delta v_\pm) + \mu_1\nabla^2\delta\rho_\pm, \label{eq:s15}
\end{align}

where $\Omega_\pm=\pm\Omega$, the signs of the rotational terms in Eqs.~\eqref{eq:s13} and
~\eqref{eq:s14} therefore differ for the two species.
 Substituting Eq.~\eqref{eq:ansatz} into Eqs.~\eqref{eq:s13}-\eqref{eq:s15} casts the system as $\lambda X=M(\mathbf q)X$ with $X=(\delta\rho_+,\delta u_+,\delta v_+,\delta\rho_-,\delta u_-,\delta v_-)^{\mathsf T}$ and
\begin{equation}
M(\mathbf q)=
\resizebox{0.60\linewidth}{!}{$\displaystyle
\begin{pmatrix}
a_\rho & -iv_0\rho_0q_x & -iv_0\rho_0q_y & 0 & 0 & 0\\
b_x & a_{xx} & a_{xy} & b_c & c_x & 0\\
b_y & a_{yx} & a_{yy} & 0 & 0 & c_y\\
0 & 0 & 0 & a_\rho & -iv_0\rho_0q_x & -iv_0\rho_0q_y\\
b_c & c_x & 0 & b_x & a_{xx} & a_{xy}\\
0 & 0 & c_y & b_y & a_{yx} & a_{yy}
\end{pmatrix}
$},
\label{eq:s16}
\end{equation}
where
\begin{equation}
\left.
\begin{aligned}
a_\rho &= -iv_0V_0q_x-\mu_1q^2,\\
b_x &= \alpha_b'V_0+\mu_2V_0-iv_0q_x,\qquad b_c=\alpha_b'V_0,\\
b_y &= -iv_0q_y, \qquad c_x=\mu_2\rho_0-4\alpha_2V_0^2, \qquad c_y=\mu_2\rho_0,\\
a_{xx} &= \alpha_b-8\alpha_2V_0^2-\nu q^2+iV_0q_x(-\lambda_1+\lambda_2+2\lambda_3),\\
a_{yy}&=\alpha_b-4\alpha_2V_0^2-\nu q^2-i\lambda_1V_0q_x,\\
a_{xy} &= i\lambda_2V_0q_y-\beta\Omega, \qquad a_{yx}=2i\lambda_3V_0q_y+\beta\Omega.
\end{aligned}
\right\}
\label{eq:19a}
\end{equation}
Growth rates follow from $\det[M(\mathbf q)-\lambda I]=0$. The ordered state is linearly unstable whenever $\max_j\operatorname{Re}\lambda_j(q)>0$ for some $j$. To evaluate the growth rates, we substitute the fixed parameter values given in the Materials and Methods section of the main manuscript, leaving $\Omega$ and $v_0$ as control parameters. For longitudinal perturbations with $q_x=q$ and $q_y=0$, Eq.~\eqref{eq:s16} becomes
\begin{equation}
M=
\resizebox{0.90\linewidth}{!}{$\displaystyle
\begin{pmatrix}
-i\tfrac{v_0q}{2}-\tfrac{q^2}{10} & -i\tfrac{3v_0q}{8} & 0 & 0 & 0 & 0\\
\tfrac{101}{60}-iv_0q & -3-q^2 & -\Omega & \tfrac43 & -\tfrac{219}{80} & 0\\
0 & \Omega & -q^2-\tfrac{9}{50}\,iv_0q & 0 & 0 & \tfrac{21}{80}\\
0 & 0 & 0 & -i\tfrac{v_0q}{2}-\tfrac{q^2}{10} & -i\tfrac{3v_0q}{8} & 0\\
\tfrac43 & -\tfrac{219}{80} & 0 & \tfrac{101}{60}-iv_0q & -3-q^2 & \Omega\\
0 & 0 & \tfrac{21}{80} & 0 & -\Omega & -q^2-\tfrac{9}{50}\,iv_0q
\end{pmatrix}
$}.
\label{eq:s17}
\end{equation}
The real part of the trace of the above matrix is always positive for small $q$. Hence, at least one of the modes is certainly unstable for a small wave vector. Further, we can plot the full dispersion relation for the largest eigenvalue for different $v_0$ and $\Omega$. In Figure~\ref{figs5} we show the plot of the largest positive eigenvalue $\Lambda(q)$ vs. $q$ for two different $v_0 = 0.5$ and $1.0$ for different $\Omega$. We can clearly see the strongest instability at intermediate $\Omega$, while for $v_0 = 1.0$, the instability weakens for both small and large $\Omega$.
Starting from small $\Omega \sim 0.01$, first the positive contribution increases with $\Omega$, and then, for larger $\Omega$, it starts to decrease again.

\FloatBarrier
\subsection{Critical chirality in the \texorpdfstring{$V_0=0$}{V0=0} limit}
We now consider the homogeneous state with $V_0=0$~\cite{levis2019activity}, while retaining a finite self-propulsion speed $v_0$. For a longitudinal perturbation
$\mathbf{q}=(q,0)$, the exchange symmetry between the two species separates
the six-dimensional problem according to
\begin{equation}
\delta\rho_-=s\,\delta\rho_+,\qquad
\delta u_-=s\,\delta u_+,\qquad
\delta v_-=-s\,\delta v_+,
\qquad s=\pm1.
\end{equation}
Defining $\mathbf{X}_s=
\left(
\delta\rho_+,\delta u_+,\delta v_+
\right)^{\mathrm T}$,
the reduced eigenvalue problem becomes
\begin{equation}
\lambda\mathbf{X}_s=M_s(q)\mathbf{X}_s,
\qquad
M_s(q)=
\begin{pmatrix}
-\mu_1q^2
&
-iv_0\rho_0q
&
0
\\
-iv_0q
&
\alpha_b-\nu q^2+s\mu_2\rho_0
&
-\beta\Omega
\\
0
&
\beta\Omega
&
\alpha_b-\nu q^2-s\mu_2\rho_0
\end{pmatrix}.
\label{eq:reduced_matrix_V0_zero}
\end{equation}

 $\beta = \pm 1$ for positive and negative chiral species, respectively. At a critical wavevector where one of the eigenvalues becomes zero, $\lambda = 0$, $\det M_s = 0$,  Eq.~\eqref{eq:reduced_matrix_V0_zero} gives
\begin{align}
\det M_s
&=
(-\mu_1q^2)
\Big[
\left(
\alpha_b-\nu q^2+s\mu_2\rho_0
\right)
\left(
\alpha_b-\nu q^2-s\mu_2\rho_0
\right)
+(\beta\Omega)^2
\Big]
\notag\\
&\quad
-
(-iv_0\rho_0q)(-iv_0q)
\left(
\alpha_b-\nu q^2-s\mu_2\rho_0
\right)
\notag\\
&=
q^2
\Bigg[
-\mu_1
\left\{
\left(\alpha_b-\nu q^2\right)^2
-\left(\mu_2\rho_0\right)^2
+(\beta\Omega)^2
\right\}
\notag\\
&\hspace{3.2cm}
+\rho_0v_0^2
\left(
\alpha_b-\nu q^2-s\mu_2\rho_0
\right)
\Bigg].
\label{eq:determinant_Ms}
\end{align}

Since $\mu_2\rho_0>0$, the $s=-1$ sector has the larger positive
stationary threshold. In this sector, the last factor in
Eq.~\eqref{eq:determinant_Ms} is $\alpha_b-\nu q^2+\mu_2\rho_0$, whereas for $s=+1$ it is
$\alpha_b-\nu q^2-\mu_2\rho_0$.
We therefore consider the $s=-1$ sector.

For a finite-wave-number mode, $q>0$, the prefactor $q^2$ can be divided
out. Imposing $\det M_-=0$ then gives
\begin{equation}
\begin{split}
0
&=
-\mu_1
\left[
\left(\alpha_b-\nu q^2\right)^2
-\left(\mu_2\rho_0\right)^2
+(\beta\Omega)^2
\right]
\\
&\quad
+\rho_0v_0^2
\left(
\alpha_b-\nu q^2+\mu_2\rho_0
\right).
\end{split}
\label{eq:dispersion_zero}
\end{equation}

Solving for $(\beta\Omega)^2$, we obtain the stationary
determinant-neutral curve
\begin{equation}
(\beta\Omega)^2
=
\left(\mu_2\rho_0\right)^2
-
\left(\alpha_b-\nu q^2\right)^2
+
\frac{\rho_0}{\mu_1}v_0^2
\left(
\alpha_b-\nu q^2+\mu_2\rho_0
\right).
\label{eq:neutral_curve_V0_zero}
\end{equation}

To obtain the largest possible chirality along this neutral curve, we
maximize the right-hand side of Eq.~\eqref{eq:neutral_curve_V0_zero} with respect to $q^2$. Its first derivative is
\begin{equation}
\frac{\partial(\beta\Omega)^2}{\partial q^2}
=
2\nu\left(\alpha_b-\nu q^2\right)
-
\frac{\rho_0\nu}{\mu_1}v_0^2.
\label{eq:first_derivative}
\end{equation}

At the maximum, $\left.\frac{\partial(\beta\Omega)^2}{\partial q^2} \right|_{q=q_c} =0.$

Therefore,
\begin{equation}
\alpha_b-\nu q_c^2
=
\frac{\rho_0}{2\mu_1}v_0^2.
\label{eq:maximum_condition}
\end{equation}

The second derivative is $\frac{\partial^2(\beta\Omega)^2}
{\partial(q^2)^2}=-2\nu^2<0$,
confirming that this stationary point is a maximum.

Rearranging Eq.~\eqref{eq:maximum_condition}, the critical wave number is
$q_c^2
=
\frac{1}{\nu}
\left(
\alpha_b-\frac{\rho_0}{2\mu_1}v_0^2
\right)$.

Substituting in Eq.~\eqref{eq:neutral_curve_V0_zero} gives
\begin{equation}
\begin{split}
(\beta\Omega_c)^2
&=
\left(\mu_2\rho_0\right)^2
-
\left(
\frac{\rho_0}{2\mu_1}v_0^2
\right)^2 +
\frac{\rho_0}{\mu_1}v_0^2
\left(
\frac{\rho_0}{2\mu_1}v_0^2
+\mu_2\rho_0
\right)
\\
&=
\left(
\mu_2\rho_0
+
\frac{\rho_0}{2\mu_1}v_0^2
\right)^2.
\end{split}
\label{eq:beta_omega_c}
\end{equation}

Taking the non-negative chirality magnitude, we obtain
\begin{equation}
\boxed{
\Omega_c(v_0)
=
\frac{1}{|\beta|}
\left(
\mu_2\rho_0
+
\frac{\rho_0}{2\mu_1}v_0^2
\right).
}
\label{eq:Omega_c_V0_zero}
\end{equation}
Eq.~\eqref{eq:Omega_c_V0_zero} provides the finite-wavenumber stability boundary of the homogeneous polar state. The critical chirality increases quadratically with self-propulsion.

Consequently, reducing $v_0$ lowers the chirality required to remove the finite-wavenumber stationary instability. Equivalently, for fixed $\Omega$, sufficiently weak self-propulsion cannot sustain this instability, and the homogeneous state becomes linearly selected.

This result provides a linear-stability interpretation of the contraction of the structured region in the state map as self-propulsion is reduced. In particular, the turbulence-homogeneous crossover occurs at progressively smaller $\Omega$ when $v_0$ is decreased, consistent with the numerical simulations.

\FloatBarrier

\clearpage
\bibliographystyle{apsrev4-2}
\bibliography{arxiv}

@article{marchetti2013hydrodynamics,
  title={Hydrodynamics of soft active matter},
  author={Marchetti, M Cristina and Joanny, Jean-Fran{\c{c}}ois and Ramaswamy, Sriram and Liverpool, Tanniemola B and Prost, Jacques and Rao, Madan and Simha, R Aditi},
  journal={Reviews of modern physics},
  volume={85},
  number={3},
  pages={1143--1189},
  year={2013},
  publisher={APS}
}

@article{kiran2023irreversibility,
  title={Irreversibility in bacterial turbulence: Insights from the mean-bacterial-velocity model},
  author={Kiran, Kolluru Venkata and Gupta, Anupam and Verma, Akhilesh Kumar and Pandit, Rahul},
  journal={Physical Review Fluids},
  volume={8},
  number={2},
  pages={023102},
  year={2023},
  publisher={APS}
}

@article{pandit2026low,
  title={Low-Reynolds-number two-dimensional elastic, binary-fluid, and magnetohydrodynamic turbulence: an overview},
  author={Pandit, Rahul and Padhan, Nadia Bihari and Yadav, Sharad Kumar and Gupta, Anupam},
  journal={Reviews of Modern Plasma Physics},
  volume={10},
  number={1},
  pages={19},
  year={2026},
  publisher={Springer}
}

@article{pandit2025particles,
  title={Particles and fields in minimal hydrodynamic models for active turbulence},
  author={Pandit, Rahul and Kiran, Kolluru Venkata},
  journal={Europhysics Letters},
  volume={150},
  number={1},
  pages={13001},
  year={2025},
  publisher={IOP Publishing}
}

@article{boffetta2012two,
  title={Two-dimensional turbulence},
  author={Boffetta, Guido and Ecke, Robert E},
  journal={Annual Review of Fluid Mechanics},
  volume={44},
  number={1},
  pages={427--451},
  year={2012},
  publisher={Annual Reviews}
}

@article{pandit2017overview,
  title={An overview of the statistical properties of two-dimensional turbulence in fluids with particles, conducting fluids, fluids with polymer additives, binary-fluid mixtures, and superfluids},
  author={Pandit, Rahul and Banerjee, Debarghya and Bhatnagar, Akshay and Brachet, Marc and Gupta, Anupam and Mitra, Dhrubaditya and Pal, Nairita and Perlekar, Prasad and Ray, Samriddhi Sankar and Shukla, Vishwanath and others},
  journal={Physics of Fluids},
  volume={29},
  number={11},
  year={2017},
  publisher={AIP Publishing}
}

@book{frisch1995turbulence,
  title={Turbulence: the legacy of AN Kolmogorov},
  author={Frisch, Uriel},
  year={1995},
  publisher={Cambridge university press}
}

@article{bratanov2015new,
  title={New class of turbulence in active fluids},
  author={Bratanov, Vasil and Jenko, Frank and Frey, Erwin},
  journal={Proceedings of the National Academy of Sciences},
  volume={112},
  number={49},
  pages={15048--15053},
  year={2015},
  publisher={National Acad Sciences}
}

@article{bechinger2016active,
  title={Active particles in complex and crowded environments},
  author={Bechinger, Clemens and Di Leonardo, Roberto and L{\"o}wen, Hartmut and Reichhardt, Charles and Volpe, Giorgio and Volpe, Giovanni},
  journal={Reviews of modern physics},
  volume={88},
  number={4},
  pages={045006},
  year={2016},
  publisher={APS}
}

@article{alert2022active,
  title={Active turbulence},
  author={Alert, Ricard and Casademunt, Jaume and Joanny, Jean-Fran{\c{c}}ois},
  journal={Annual Review of Condensed Matter Physics},
  volume={13},
  number={1},
  pages={143--170},
  year={2022},
  publisher={Annual Reviews}
}

@article{su2013sperm,
  title={Sperm trajectories form chiral ribbons},
  author={Su, Ting-Wei and Choi, Inkyum and Feng, Jiawen and Huang, Kalvin and McLeod, Euan and Ozcan, Aydogan},
  journal={Scientific reports},
  volume={3},
  number={1},
  pages={1664},
  year={2013},
  publisher={Nature Publishing Group UK London}
}

@article{grober2026hydrodynamic,
  title={The hydrodynamic torque dipole from rotary bacterial flagella powers symmetric discs},
  author={Grober, Daniel and Dhar, Tanumoy and Saintillan, David and Palacci, J{\'e}r{\'e}mie},
  journal={Nature Physics},
  pages={1--8},
  year={2026},
  publisher={Nature Publishing Group UK London}
}

@article{grober2023unconventional,
  title={Unconventional colloidal aggregation in chiral bacterial baths},
  author={Grober, Daniel and Palaia, Ivan and U{\c{c}}ar, Mehmet Can and Hannezo, Edouard and {\v{S}}ari{\'c}, An{\dj}ela and Palacci, J{\'e}r{\'e}mie},
  journal={Nature Physics},
  volume={19},
  number={11},
  pages={1680--1688},
  year={2023},
  publisher={Nature Publishing Group UK London}
}

@article{lauga2006swimming,
  title={Swimming in circles: motion of bacteria near solid boundaries},
  author={Lauga, Eric and DiLuzio, Willow R and Whitesides, George M and Stone, Howard A},
  journal={Biophysical journal},
  volume={90},
  number={2},
  pages={400--412},
  year={2006},
  publisher={Elsevier}
}

@article{drescher2009dancing,
  title={Dancing volvox: hydrodynamic bound states of swimming algae},
  author={Drescher, Knut and Leptos, Kyriacos C and Tuval, Idan and Ishikawa, Takuji and Pedley, Timothy J and Goldstein, Raymond E},
  journal={Physical review letters},
  volume={102},
  number={16},
  pages={168101},
  year={2009},
  publisher={APS}
}

@article{eisenmann2026chirality,
  title={Chirality inversion and odd transport in a suspension of living rotors},
  author={Eisenmann, Isabelle and Cosme, Pedro and van Sterkenburg, Hannah and Franca, Hugo and Seguy, Titouan and Tatulea-Codrean, Maria and Jalaal, Maziyar},
  journal={arXiv preprint arXiv:2610.41016},
  year={2026}
}

@article{samatas2023hydrodynamic,
  title={Hydrodynamic synchronization of chiral microswimmers},
  author={Samatas, Sotiris and Lintuvuori, Juho},
  journal={Physical Review Letters},
  volume={130},
  number={2},
  pages={024001},
  year={2023},
  publisher={APS}
}

@article{thampi2016active,
  title={Active micromachines: Microfluidics powered by mesoscale turbulence},
  author={Thampi, Sumesh P and Doostmohammadi, Amin and Shendruk, Tyler N and Golestanian, Ramin and Yeomans, Julia M},
  journal={Science advances},
  volume={2},
  number={7},
  pages={e1501854},
  year={2016},
  publisher={American Association for the Advancement of Science}
}

@article{thampi2016activeA,
  title={Active turbulence in active nematics},
  author={Thampi, SumeshP and Yeomans, JuliaM},
  journal={The European Physical Journal Special Topics},
  volume={225},
  number={4},
  pages={651--662},
  year={2016},
  publisher={Springer}
}

@article{mukherjee2023intermittency,
  title={Intermittency, fluctuations and maximal chaos in an emergent universal state of active turbulence},
  author={Mukherjee, Siddhartha and Singh, Rahul K and James, Martin and Ray, Samriddhi Sankar},
  journal={Nature Physics},
  volume={19},
  number={6},
  pages={891--897},
  year={2023},
  publisher={Nature Publishing Group UK London}
}

@article{jain2025instabilities,
  title={Instabilities and turbulence in extensile swimmer suspensions},
  author={Jain, Purnima and Rana, Navdeep and Benzi, Roberto and Perlekar, Prasad},
  journal={Physical Review Fluids},
  volume={10},
  number={11},
  pages={114602},
  year={2025},
  publisher={APS}
}

@article{kiran2025onset,
  title={Onset of intermittency and multiscaling in active turbulence},
  author={Kiran, Kolluru Venkata and Kumar, Kunal and Gupta, Anupam and Pandit, Rahul and Ray, Samriddhi Sankar},
  journal={Physical Review Letters},
  volume={134},
  number={8},
  pages={088302},
  year={2025},
  publisher={APS}
}

@article{baruah2026first,
  title={First observation of turbulence-like state in dense algal suspensions},
  author={Baruah, Prince Vibek and Padhan, Nadia Bihari and Maji, Biswajit and Pandit, Rahul and Sharma, Prerna},
  journal={Physics of Fluids},
  volume={38},
  number={5},
  year={2026},
  publisher={AIP Publishing}
}

@article{wensink2012meso,
  title={Meso-scale turbulence in living fluids},
  author={Wensink, Henricus H and Dunkel, J{\"o}rn and Heidenreich, Sebastian and Drescher, Knut and Goldstein, Raymond E and L{\"o}wen, Hartmut and Yeomans, Julia M},
  journal={Proceedings of the national academy of sciences},
  volume={109},
  number={36},
  pages={14308--14313},
  year={2012},
  publisher={National Academy of Sciences}
}

@article{dunkel2013fluid,
  title={Fluid dynamics of bacterial turbulence},
  author={Dunkel, J{\"o}rn and Heidenreich, Sebastian and Drescher, Knut and Wensink, Henricus H and B{\"a}r, Markus and Goldstein, Raymond E},
  journal={Physical review letters},
  volume={110},
  number={22},
  pages={228102},
  year={2013},
  publisher={APS}
}

@article{alert2020universal,
  title={Universal scaling of active nematic turbulence},
  author={Alert, Ricard and Joanny, Jean-Fran{\c{c}}ois and Casademunt, Jaume},
  journal={Nature Physics},
  volume={16},
  number={6},
  pages={682--688},
  year={2020},
  publisher={Nature Publishing Group UK London}
}

@article{sanchez2012spontaneous,
  title={Spontaneous motion in hierarchically assembled active matter},
  author={Sanchez, Tim and Chen, Daniel TN and DeCamp, Stephen J and Heymann, Michael and Dogic, Zvonimir},
  journal={Nature},
  volume={491},
  number={7424},
  pages={431--434},
  year={2012},
  publisher={Nature Publishing Group UK London}
}

@article{biferale2005anisotropy,
  title={Anisotropy in turbulent flows and in turbulent transport},
  author={Biferale, Luca and Procaccia, Itamar},
  journal={Physics Reports},
  volume={414},
  number={2-3},
  pages={43--164},
  year={2005},
  publisher={Elsevier}
}

@inproceedings{kolmogorov1941dissipation,
  title={Dissipation of energy in the locally isotropic turbulence},
  author={Kolmogorov, Andrey Nikolaevich},
  booktitle={Dokl. Akad. Nauk. SSSR},
  volume={32},
  pages={19--21},
  year={1941}
}

@article{kokot2017active,
  title={Active turbulence in a gas of self-assembled spinners},
  author={Kokot, Ga{\v{s}}per and Das, Shibananda and Winkler, Roland G and Gompper, Gerhard and Aranson, Igor S and Snezhko, Alexey},
  journal={Proceedings of the National Academy of Sciences},
  volume={114},
  number={49},
  pages={12870--12875},
  year={2017},
  publisher={National Academy of Sciences}
}

@article{kushwaha2025flocking,
  title={From flocking to condensation: Collective dynamics in binary chiral active matter},
  author={Kushwaha, Divya and Mishra, Shradha},
  journal={Physica A: Statistical Mechanics and its Applications},
  pages={130897},
  year={2025},
  publisher={Elsevier}
}

@article{benisty2015antibiotic,
  title={Antibiotic-induced anomalous statistics of collective bacterial swarming},
  author={Benisty, Sivan and Ben-Jacob, Eshel and Ariel, Gil and Be’er, Avraham},
  journal={Physical review letters},
  volume={114},
  number={1},
  pages={018105},
  year={2015},
  publisher={APS}
}

@article{liebchen2017collective,
  title={Collective behavior of chiral active matter: Pattern formation and enhanced flocking},
  author={Liebchen, Benno and Levis, Demian},
  journal={Physical review letters},
  volume={119},
  number={5},
  pages={058002},
  year={2017},
  publisher={APS}
}

@article{levis2019simultaneous,
  title={Simultaneous phase separation and pattern formation in chiral active mixtures},
  author={Levis, Demian and Liebchen, Benno},
  journal={Physical Review E},
  volume={100},
  number={1},
  pages={012406},
  year={2019},
  publisher={APS}
}

@article{huang2024collective,
  title={Collective motion of binary chiral particle mixtures with environmental complex noise},
  author={Huang, Jun and Shao, Zhi-Gang},
  journal={Physical Review E},
  volume={110},
  number={3},
  pages={034135},
  year={2024},
  publisher={APS}
}

@article{toner1995long,
  title={Long-range order in a two-dimensional dynamical XY model: how birds fly together},
  author={Toner, John and Tu, Yuhai},
  journal={Physical review letters},
  volume={75},
  number={23},
  pages={4326},
  year={1995},
  publisher={APS}
}

@article{vicsek1995novel,
  title={Novel type of phase transition in a system of self-driven particles},
  author={Vicsek, Tam{\'a}s and Czir{\'o}k, Andr{\'a}s and Ben-Jacob, Eshel and Cohen, Inon and Shochet, Ofer},
  journal={Physical review letters},
  volume={75},
  number={6},
  pages={1226},
  year={1995},
  publisher={APS}
}

@article{mijalkov2013sorting,
  title={Sorting of chiral microswimmers},
  author={Mijalkov, Mite and Volpe, Giovanni},
  journal={Soft Matter},
  volume={9},
  number={28},
  pages={6376--6381},
  year={2013},
  publisher={The Royal Society of Chemistry}
}

@article{maitra2019spontaneous,
  title={Spontaneous rotation can stabilise ordered chiral active fluids},
  author={Maitra, Ananyo and Lenz, Martin},
  journal={Nature communications},
  volume={10},
  number={1},
  pages={920},
  year={2019},
  publisher={Nature Publishing Group UK London}
}

@article{maji2025emergent,
  title={Emergent turbulence and coarsening arrest in active-spinner fluids},
  author={Maji, Biswajit and Padhan, Nadia Bihari and Pandit, Rahul},
  journal={Communications Physics},
  volume={8},
  number={1},
  pages={488},
  year={2025},
  publisher={Nature Publishing Group UK London}
}

@article{reeves2021emergence,
  title={Emergence of lanes and turbulent-like motion in active spinner fluid},
  author={Reeves, Cody J and Aranson, Igor S and Vlahovska, Petia M},
  journal={Communications Physics},
  volume={4},
  number={1},
  pages={92},
  year={2021},
  publisher={Nature Publishing Group UK, London}
}

@article{okubo1970horizontal,
  author  = {Okubo, Akira},
  title   = {Horizontal dispersion of floatable particles
             in the vicinity of velocity singularities
             such as convergences},
  journal = {Deep Sea Research and Oceanographic Abstracts},
  volume  = {17},
  number  = {3},
  pages   = {445--454},
  year    = {1970},
  doi     = {10.1016/0011-7471(70)90059-8}
}

@article{weiss1991dynamics,
  author  = {Weiss, John},
  title   = {The dynamics of enstrophy transfer
             in two-dimensional hydrodynamics},
  journal = {Physica D: Nonlinear Phenomena},
  volume  = {48},
  number  = {2-3},
  pages   = {273--294},
  year    = {1991},
  doi     = {10.1016/0167-2789(91)90088-Q}
}

@article{boffetta2010evidence,
  author  = {Boffetta, Guido and Musacchio, Stefano},
  title   = {Evidence for the double cascade scenario
             in two-dimensional turbulence},
  journal = {Physical Review E},
  volume  = {82},
  pages   = {016307},
  year    = {2010},
  doi     = {10.1103/PhysRevE.82.016307}
}

@article{boffetta2007energy,
  title={Energy and enstrophy fluxes in the double cascade of two-dimensional turbulence},
  author={Boffetta, Guido},
  journal={Journal of Fluid Mechanics},
  volume={589},
  pages={253--260},
  year={2007},
  publisher={Cambridge University Press}
}

@article{kraichnan1967inertial,
  author  = {Kraichnan, Robert H.},
  title   = {Inertial Ranges in Two-Dimensional Turbulence},
  journal = {The Physics of Fluids},
  volume  = {10},
  number  = {7},
  pages   = {1417--1423},
  year    = {1967},
  doi     = {10.1063/1.1762301}
}

@article{benzi1993extended,
  title={Extended self-similarity in turbulent flows},
  author={Benzi, Roberto and Ciliberto, Sergio and Tripiccione, Raffaele and Baudet, Christophe and Massaioli, F and Succi, S},
  journal={Physical review E},
  volume={48},
  number={1},
  pages={R29},
  year={1993},
  publisher={APS}
}

@article{bertin2009hydrodynamic,
  title={Hydrodynamic equations for self-propelled particles: microscopic derivation and stability analysis},
  author={Bertin, Eric and Droz, Michel and Gr{\'e}goire, Guillaume},
  journal={Journal of Physics A: Mathematical and Theoretical},
  volume={42},
  number={44},
  pages={445001},
  year={2009}
}

@article{levis2019activity,
  title={Activity induced synchronization: Mutual flocking and chiral self-sorting},
  author={Levis, Demian and Pagonabarraga, Ignacio and Liebchen, Benno},
  journal={Physical Review Research},
  volume={1},
  number={2},
  pages={023026},
  year={2019},
  publisher={APS}
}

\end{document}